\documentclass[a4paper,11pt]{article}
\usepackage{jheppub, bm, color} 
\usepackage{amssymb,amsfonts,slashed,amsthm,amsmath,graphicx, soul, empheq}
\usepackage[caption=false]{subfig}
\usepackage{float}
\usepackage{subcaption}  
\usepackage{placeins}
\usepackage{mathrsfs}
\usepackage{booktabs}
\usepackage{enumitem}

\begin{document}

\newcommand{\vev}[1]{ \left\langle {#1} \right\rangle }
\newcommand{\bra}[1]{ \langle {#1} | }
\newcommand{\ket}[1]{ | {#1} \rangle }
\newcommand{\eV}{ \ {\rm eV} }
\newcommand{\KeV}{ \ {\rm keV} }
\newcommand{\MeV}{\  {\rm MeV} }
\newcommand{\GeV}{\  {\rm GeV} }
\newcommand{\TeV}{\  {\rm TeV} }
\newcommand{\1}{\mbox{1}\hspace{-0.25em}\mbox{l}}
\newcommand{\Red}[1]{{\color{red} {#1}}}

\newcommand{\lmk}{\left(}  
\newcommand{\rmk}{\right)}
\newcommand{\lkk}{\left[}  
\newcommand{\rkk}{\right]}
\newcommand{\lhk}{\left \{ }  
\newcommand{\rhk}{\right \} }
\newcommand{\del}{\partial}  
\newcommand{\la}{\left\langle} 
\newcommand{\ra}{\right\rangle}
\newcommand{\half}{\frac{1}{2}}

\newcommand{\bea}{\begin{array}}
\newcommand{\eea}{\end{array}}
\newcommand{\beq}{\begin{eqnarray}}
\newcommand{\eeq}{\end{eqnarray}}
\newcommand{\eq}[1]{Eq.~(\ref{#1})}

\newcommand{\dd}{\mathrm{d}}
\newcommand{\Mpl}{M_{\rm Pl}}
\newcommand{\mg}{m_{3/2}}
\newcommand{\abs}[1]{\left\vert {#1} \right\vert}
\newcommand{\mphi}{m_{\phi}}
\newcommand{\Hz}{\ {\rm Hz}}
\newcommand{\for}{\quad \text{for }}
\newcommand{\Min}{\text{Min}}
\newcommand{\Max}{\text{Max}}
\newcommand{\Kahler}{K\"{a}hler }
\newcommand{\cphi}{\varphi}
\newcommand{\Tr}{\text{Tr}}
\newcommand{\diag}{{\rm diag}}

\newcommand{\SUf}{SU(3)_{\rm f}}
\newcommand{\Upq}{U(1)_{\rm PQ}}
\newcommand{\Zpq}{Z^{\rm PQ}_3}
\newcommand{\Cpq}{C_{\rm PQ}}
\newcommand{\ubar}{u^c}
\newcommand{\dbar}{d^c}
\newcommand{\ebar}{e^c}
\newcommand{\nubar}{\nu^c}
\newcommand{\Ndw}{N_{\rm DW}}
\newcommand{\Fpq}{F_{\rm PQ}}
\newcommand{\fpq}{v_{\rm PQ}}
\newcommand{\Br}{{\rm Br}}
\newcommand{\Lag}{\mathcal{L}}
\newcommand{\Lqcd}{\Lambda_{\rm QCD}}

\newcommand{\ji}{j_{\rm inf}} 
\newcommand{\jb}{j_{B-L}} 
\newcommand{\M}{M} 
\newcommand{\im}{{\rm Im} }
\newcommand{\re}{{\rm Re} }

\def\lrf#1#2{ \left(\frac{#1}{#2}\right)}
\def\lrfp#1#2#3{ \left(\frac{#1}{#2} \right)^{#3}}
\def\lrp#1#2{\left( #1 \right)^{#2}}
\def\REF#1{Ref.~\cite{#1}}
\def\SEC#1{Sec.~\ref{#1}}
\def\FIG#1{Fig.~\ref{#1}}
\def\EQ#1{Eq.~(\ref{#1})}
\def\EQS#1{Eqs.~(\ref{#1})}
\def\TEV#1{10^{#1}{\rm\,TeV}}
\def\GEV#1{10^{#1}{\rm\,GeV}}
\def\MEV#1{10^{#1}{\rm\,MeV}}
\def\KEV#1{10^{#1}{\rm\,keV}}
\def\blue#1{\textcolor{blue}{#1}}
\def\red#1{\textcolor{blue}{#1}}

\newcommand{\eff}{\Delta N_{\rm eff}}
\newcommand{\neff}{\Delta N_{\rm eff}}
\newcommand{\cc}{\Omega_\Lambda}
\newcommand{\Mpc}{\ {\rm Mpc}}
\newcommand{\Msolar}{M_\odot}

\def\my#1{\textcolor{blue}{#1}}
\def\MY#1{\textcolor{blue}{[{\bf MY:} #1}]}


\begin{flushright}
TU-1338\\ 
\end{flushright}

\title{
Viscous Dissipation of Gravitational Waves from Cosmic Strings
}

\author{Kazuto Nakamura}
\affiliation{Department of Physics, Tohoku University, Sendai, Miyagi 980-8578, Japan}

\abstract{
When gravitational waves (GWs) continuously propagate through a viscous fluid, viscous dissipation heats the fluid, while the GWs lose a corresponding amount of energy.
In this study, we develop a method for incorporating the viscous dissipation during GW propagation into the calculation of the GW spectrum from continuously emitting sources.
In particular, as an example, we consider neutral hydrogen during the Dark Ages as the dissipative medium and the cosmic strings as the GW source. 
We further analytically investigate the frequency dependence of the dissipated GW energy spectrum, focusing on the case in which the cosmic string network fully follows the scaling solution in radiation dominant universe, and performed numerical calculations by using the extended VOS model. 
Although we find that the dissipation effect on GW spectrum is extremely small and difficult to detect in this particular case, our method can be applied to other cosmological epochs, dissipative media, and GW sources, making it a useful framework for systematically investigating GW dissipation in a wide range of cosmological scenarios.
}

\emailAdd{kazuto.nakamura.q7@dc.tohoku.ac.jp}

\maketitle
\flushbottom

\newpage

\section{Introduction\label{sec:Introduction}}
Recent progress in the observation of gravitational waves (GWs) has opened a new field for observationally testing the Beyond Standard Model (BSM) by predicting the resulting stochastic GWs from sources beyond the Standard Model (SM).
In particular, observations by pulsar timing arrays (PTAs) \cite{1990ApJ...361..300F}, such as NANOGrav \cite{NANOGrav:2023gor}, have provided compelling evidence for stochastic GW backgrounds, motivating a wide variety of interpretations based on BSM physics.

Predictions of stochastic GW backgrounds are sensitive to the dynamics of their sources.
The production mechanisms of the stochastic GW background can be broadly classified into two categories.
The first category consists of primordial GWs originating from inflation, whose production can be encoded in the initial conditions when studying only post-inflationary evolution of GWs, while the second category consists of GWs dynamically generated by various physical processes after inflation.
Examples of such GW sources include cosmic strings~\cite{Vilenkin:1981bx, Vachaspati:1984gt, Vilenkin:2000jqa}, scalar-induced GWs (SIGW)~\cite{Ananda:2006af, Baumann:2007zm, Kohri:2018awv}, first-order phase transitions (FOPTs)~\cite{Kosowsky:1992vn, Huber:2008hg, Caprini:2009fx, Jinno:2016vai}, and domain walls~\cite{Kawasaki:2011vv, Hiramatsu:2013qaa, Gruber:2024pqh}, each of which has been extensively studied in the literature.
In particular, cosmic strings and domain walls are characterized by continuous GW emission throughout the evolution of their networks.
It has been pointed out that conventional stable cosmic strings are unlikely to account for the GW signal observed by NANOGrav~\cite{NANOGrav:2023hvm}.
On the other hand, the possibility that the signal originates from nonstandard cosmic string scenarios, such as cosmic superstrings and metastable cosmic strings, have been actively discussed as possible origin of the signal~\cite{Ellis:2023tsl,Nakamura:2025ptd, Yamada:2022imq,Buchmuller:2020lbh}. 
Each GW source produces a spectrum with characteristic frequency dependence, and especially for cosmic strings, the GW spectrum spans a wide range of frequencies.

Although the interaction between GWs and matter is weak, it is known that GWs experience damping when they propagate through matter.
There are two main damping mechanisms.
The first is collisional dissipation, and the second is collisionless damping.
For the latter, Weinberg investigated the damping of primordial GWs by anisotropic stress generated by free streaming neutrinos in Ref.~\cite{Weinberg:2003ur}, and found that the squared amplitude of GWs that reenters the horizon during the radiation dominant era is reduced by approximately 35\%.
In contrast, for collisional dissipation, since the propagation of GWs induces relative velocities within a viscous fluid, these GWs give rise to a shear rate in the fluid.
The resulting shear stress leads to viscous dissipation, thereby heating the fluid.
In other words, since GWs experience dissipation depending on the properties of the fluid, there should be an associated energy loss, and the observable GW spectrum should be affected by such dissipation.
In Ref.~\cite{Hawking:1966qi}, Hawking showed the damping rate of GWs propagating through a viscous fluid within the regime of validity of the fluid approximation.
In addition, Ref.~\cite{Goswami:2016tsu} considered GW propagation through a cosmological fluid with shear viscosity and investigated the possibility of constraining the viscosity coefficients of dark matter and dark energy using GW observations from binary black hole mergers.
Furthermore, Ref.~\cite{Baym:2017xvh} generalized the formulation of collisional dissipation and collisionless damping (Landau damping) through the Boltzmann equation.

Previous studies of the collisional dissipation for primordial GWs have primarily focused on the photon-baryon plasma before recombination.
For example, Ref.~\cite{Chluba:2014qia} investigated the process by which photon anisotropies induced by primordial GWs are dissipated through Thomson scattering, giving rise to CMB spectral distortions.
Ref~\cite{Fanizza:2025ykc} also investigated the effect of viscous dissipation on the primordial GW spectrum by considering the photon-baryon plasma as a viscous fluid.

On the other hands, after the recombination, baryonic matter consists predominantly of neutral hydrogen, changing the microscopic processes responsible for GW dissipation.
Since collisions between neutral hydrogen atoms also give rise to shear viscosity, GWs propagating during Dark Ages are expected to undergo collisional dissipation.
However, the effects of the viscosity of neutral hydrogen on the propagation of GWs have not been directly addressed in the aforementioned studies, which primarily focused on the photon-baryon plasma.
Furthermore, these studies mainly investigated the effects of collisional dissipation on primordial GWs by using the Boltzmann equation and the linearized Einstein equations.
Consequently, their approaches cannot be straightforwardly applied to the calculation of stochastic GW spectra from continuously emitting sources, such as cosmic strings.

The Dark Ages also provide a relatively simple cosmological environment for quantitatively evaluating GW dissipation, as the effects of heating and ionization by radiation from astrophysical sources are small.
In recent years, observations of the Dark Ages through the 21 cm line of neutral hydrogen have attracted increasing attention as an important goal of future precision cosmology \cite{Mondal:2023xjx, Pritchard:2011xb}, reflecting a growing interest in the physics of this epoch.

In this work, we develop a prescription for the calculation of the stochastic GW background continuously generated by BSM sources, rather than primordial GWs from inflation, while incorporating the cumulative effects of dissipation by neutral hydrogen during the Dark Ages.
As a concrete example, we focus on cosmic strings as a source of GW backgrounds.
The scaling behavior of the cosmic string network gives rise to a GW spectrum spanning a wide range of frequencies, allowing us to investigate the frequency dependence of the dissipation effect.
In the realistic scenario considered here, we find that the effect of dissipation on the GW spectrum is extremely small, making its observational detection highly challenging.
This is partly because neutral hydrogen atoms have non-relativistic velocities and because GWs at frequencies most susceptible to dissipation are predominantly emitted after the Dark Ages.
Nevertheless, our method can be readily extended to other cosmological epochs, viscous gaseous media, and GW sources.
This is because, as we show, the dissipation effect can be incorporated into conventional calculations of GW spectra by simply multiplying the contribution at each emission time by a factor $e^{-\tau_{\rm diss}}$ and then integrating over the emission time, without requiring substantial modifications to the existing framework.

The remainder of this paper is organized as follows.
In sec.~\ref{sec:viscous dissipation due to the GWs}, we provide the formulation for the calculation of the cosmic string origin GW spectrum, including dissipation effects.
In sec.~\ref{sec:ex cosmic string}, we show the numerical result of dissipated GW energy spectrum and the fractional reduction for the GWs emitted by cosmic strings.
In Sec.~\ref{sec:conclusion}, we discuss the observability of the dissipation effect and compare our results with previous studies.
In addition, we provide an overview of the VOS model, which describes the statistical evolution of cosmic string networks in Appendix~\ref{sec:dynamics of string networks}.

\section{Viscous Dissipation due to the GWs\label{sec:viscous dissipation due to the GWs}}
In this section, we provide the formulation of the dissipative effect in the GWs that propagate through a thermal equilibrium gas.
In Sec.~\ref{sec:collision}, we provide the microscopic picture of energy transportation from GWs to the particles of gas encountered during their propagation.
In Sec.~\ref{sec:formulation of dissipated energy}, we derive this formulation by considering monochromatic GW.
In Sec.~\ref{sec:GW calculation method}, we explain the standard method for calculating the GW spectrum emitted from cosmic strings.

\subsection{Collisions in the GW background\label{sec:collision}}
In the GW background, particle collisions can convert the energy carried by GWs into the internal energy of these particles.

\begin{figure}
    \centering
    \includegraphics[width=\linewidth]{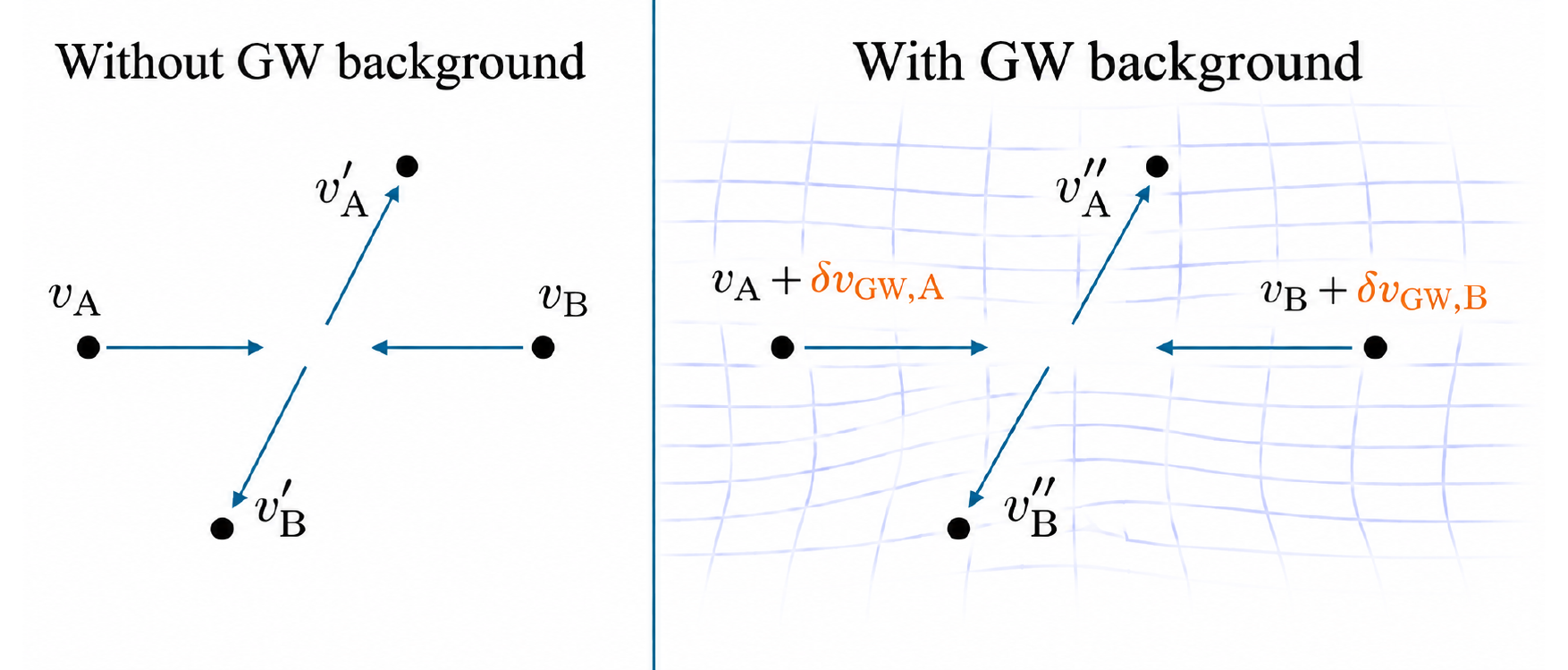}
    \caption{Schematic image of scattering with/without GW background. On the left, spacetime is flat and total energy is conserved within particles.
    On the right, oscillating spacetime due to GW induce additional velocity and energy to scattering particles.}
    \label{fig:scattering with GWBG}
\end{figure}

In flat space and in an elastic collision between two particles, as shown on the left of Fig.~\ref{fig:scattering with GWBG}, the total energy of the colliding particles is conserved before and after the collision.
On the other hand, in the presence of a GW, as shown on the right of Fig.~\ref{fig:scattering with GWBG}, the GW-induced deformation of spacetime changes the proper separation between the colliding particles, thereby inducing an additional relative velocity between them as $v\rightarrow v+\delta v_{\rm GW}$.
Therefore, in principle, continuously injecting GWs into a gas initially in thermal equilibrium for a sufficiently long time can increase the temperature and hence the internal energy of the gas provided that the GW-induced anisotropy in the distribution is sufficiently rapidly relaxed through collisions. 

These energy injections can be understood in terms of the viscous dissipation of this gas.
In the following, we describe how to incorporate the effect of viscous dissipation into the propagating GWs emitted in our universe.

\subsection{Formulation of dissipated energy of GWs \label{sec:formulation of dissipated energy}}
We consider a viscous fluid with the propagating GWs (gravitational waves) in the following metric
\begin{align}
    ds^2 = -dt^2 + a^2(t)(\delta_{ij}+h_{ij}(t,\bm{x}))dx^i dx^j.\label{eq:metric with GW}
\end{align}
In this situation, $h_{ij}(t,\bm{x})$ represents GWs, and these GWs induce a shear rate in a viscous fluid.
Specifically, we consider two points within the fluid separated by a distance  $\xi$ much smaller than the wavelength of the GWs $\xi\ll c/f_{\rm GW}$, where the spatial dependence of the GW can be neglected, and the GW can therefore be regarded as spatially uniform.
Denoting the comoving distance between the two points by $\xi_0$, the time evolution of their spatial separation can be written as 
\begin{align}
    \xi^i(t)=\lmk\delta^i_j+\frac{1}{2}h^i_j(t)\rmk a(t)\xi_0^j.
\end{align}
Therefore, the fluctuation in the relative velocity between the two points in the GW background can be written as
\begin{align}
    \delta v^i_{\rm GW}=\frac{d}{dt}\left(\xi^i(t)-a(t)\xi_0^i\right)=\frac{1}{2}\lmk Hh^i_{j}+\dot{h}^i_j\rmk\xi^j
    \label{eq:GW rel vel}
\end{align}
where $H$ is the Hubble parameter.

Adopting the transverse-traceless (TT) gauge,
\begin{align}
    \del_i h_{ij}=0\qquad h_{ij}=h_{ji}\qquad h_{ii}=0,
\end{align}
the GW perturbation propagating in the $z$-direction can be decomposed into the plus ($+$) and cross ($\times$) polarization modes as follows:
\begin{align}
    h_{ij}(t)
    =
    h_+(t)e^+_{ij}
    +
    h_\times(t)e^\times_{ij}
    =
    \begin{pmatrix}
        h_+ & h_\times & 0\\
        h_\times & -h_+ & 0\\
        0 & 0 & 0
    \end{pmatrix}.
\end{align}
where
\begin{equation}
  e^{+}_{ij}
  =\begin{pmatrix}
      1&0&0\\
      0&-1&0\\
      0&0&0
    \end{pmatrix},
  \qquad
  e^{\times}_{ij}
  =\begin{pmatrix}
      0&1&0\\
      1&0&0\\
      0&0&0
    \end{pmatrix}
\end{equation}

In the context of fluid mechanics, a deformation that changes the shape of a fluid element without changing its volume is referred to as shear strain and is characterized by the shear tensor $\sigma_{ij}$, defined as 
\begin{align}
    \sigma_{ij}=\frac{1}{2}\lmk\frac{\del v_i}{\del x_j}+\frac{\del v_j}{\del x_i}\rmk-\frac{1}{3}\delta_{ij}\theta, \quad \theta\equiv \del_i v_i.
\end{align}
The fluctuation in the relative velocity induced by this shear deformation can be written as $\delta v_i=\sigma_{ij}\xi_j$.
Similarly, since the GW perturbation $h_{ij}$ in the TT gauge is traceless, it induces a deformation that changes the shape of a fluid element without changing its volume.
Therefore, the deformation induced by the gravitational wave can be regarded as a shear deformation.
Comparing \eqref{eq:GW rel vel} with $\delta v_i=\sigma_{ij}\xi_j$ in fluid mechanics and removing the remaining contribution from isotropic cosmic expansion, we can obtain the following relation:
\begin{align}
    \sigma_{ij}=\frac{1}{2}\dot{h}_{ij}.
\end{align}
More specifically, we consider a monochromatic gravitational wave with $+$ polarization propagating in the $z$-direction:
\begin{align}
    h_{ij}(t)&=h(t)e^+_{ij}\cos \omega\lmk t-\frac{z}{c}\rmk\\
    \dot{h}_{ij}(t)&=\lkk\dot{h}\cos \omega\lmk t-\frac{z}{c}\rmk - \omega h\sin \omega\lmk t-\frac{z}{c}\rmk\rkk e^+_{ij}
\end{align}
In this case, the shear tensor can be written as 
\begin{align}
    \sigma_{ij}=\frac{1}{2}\lkk  \dot{h}\cos{\omega\lmk t-\frac{z}{c}\rmk}-\omega h \sin{\omega\lmk t-\frac{z}{c}\rmk}\rkk e_{ij}^+.
\end{align}
Since the GW amplitude scales as $h\propto a^{-1}$, we have $|\dot h|=H|h|\ll\omega|h|$ for subhorizon GWs. Therefore, the contribution from the first term in the brackets can be neglected.
We therefore obtain
\begin{align}
    \sigma_{ij}\approx-\frac{1}{2}\omega h \sin{\omega\lmk t-\frac{z}{c}\rmk} e_{ij}^+.\label{eq:GW shear tensor}
\end{align}
If the separation between the two points is along the $x$-direction $\xi^i=(d,0,0)$, the root-mean-square (rms) velocity fluctuation can be written as
\begin{align}
    \langle\delta v\rangle_{\rm rms}=\frac{\omega h d}{2\sqrt{2}}
\end{align}
For the general orientation of the separation, an $\mathcal{O}(1)$ projection factor is introduced, leading to a corresponding suppression of the velocity fluctuation
\begin{align}
    \langle\delta v\rangle_{\rm rms}=\frac{\omega h d_\perp}{2\sqrt{2}}\leq\frac{\omega h d}{2\sqrt{2}},
\end{align}
where $d_\perp$ denotes the component of the separation $d$ perpendicular to the propagation direction of the GW. 
In the following, we neglect the $\mathcal{O}(1)$ effect arising from this projection factor.

The stress arising from viscosity is described by the viscous stress tensor, which can generally be written as
\begin{align}
    \tau_{ij}=2\eta\sigma_{ij}+\zeta\theta\delta_{ij}\label{eq:viscous stress}
\end{align}
where $\eta$ is the shear viscosity, $\zeta$ is the bulk viscosity, and $\theta$ represents the volume expansion rate.
Since the GWs do not induce a volume change in the fluid, the volume expansion rate vanishes, $\theta=0$.
Therefore, the second term in \eqref{eq:viscous stress} does not contribute, and we focus only on the shear viscosity term in the following.

Taking into account the viscous stress tensor $\tau_{ij}$, the viscous energy dissipation rate per unit volume $\Phi$ can be written as 
\begin{align}
    \Phi =2\eta\sigma_{ij}\sigma_{ij}.
\end{align}
Therefore, taking \eqref{eq:GW shear tensor} into account, the averaged dissipation energy density can be written as 
\begin{align}
    \langle\Phi\rangle&=\la \frac{dU}{dtdV}\ra=\la2\eta\sigma_{ij}\sigma_{ij}\ra\notag\\[5pt]
    &\approx \frac{1}{2}\eta\omega^2h^2.
\end{align}
From kinetic theory\, the shear viscosity can be estimated by denoting the mean free time, mean free path, thermal velocity, number density of gas particles, and mass of each particle by $\tau$, $\ell$, $v_{\rm th}$, $n$, and $m$, respectively.
Using the relation $\ell\sim v_{\rm th}\tau$, the shear viscosity can be expressed as
\begin{align}
\eta
\sim n m v_{\rm th}\ell
\sim n m v_{\rm th}^2\tau
\sim n k_{\rm B}T\tau,\label{eq:standard viscosity}
\end{align}
where we have used $m v_{\rm th}^2\sim k_{\rm B}T$.
The description in terms of shear viscosity is valid only when the fluid approximation holds.
As the GW frequency increases, however, the timescale  of the GW-induced perturbation becomes shorter, making it increasingly difficult to treat the gas as a fluid in the conventional hydrodynamic limit.
Therefore, following \cite{Baym:2017xvh}, we adopt the relaxation-time approximation to incorporate the dissipation effect into the calculation of the GW spectrum beyond this limit.
Within the relaxation-time approximation, the shear viscosity can be written as
\begin{align}
    \eta_{\rm eff}(\omega)\approx \frac{nk_{\rm B}T\tau}{1+\omega^2\tau^2}.
\end{align}
Note that this relaxation-time approximation is applicable when the gas is sufficiently dilute for the
Boltzmann equation to be valid, the relaxation of the viscous stress is characterized by a single timescale $\tau_{\rm coll}$.
It is straightforward to see that $\eta_{\rm eff}(\omega)$ scales as $\omega^{0}$, that is, the frequency dependence disappears in the low frequency regime $\omega\tau\ll1$, and as $\omega^{-2}$ in the high-frequency regime $\omega\tau\gg1$,
\begin{align}
\eta_{\rm eff}(\omega)\approx
\begin{cases}
nk_{\rm B}T\tau, & \omega\tau\ll 1,\\[6pt]
\dfrac{nk_{\rm B}T}{\omega^2\tau}, & \omega\tau\gg 1.\\
\end{cases}\label{eq:eta freq dependence}
\end{align}
On the other hand, since the energy density of a monochromatic GW can be written as 
\begin{align}
    \rho_{\rm GW}=\frac{\omega^2h^2}{32\pi G},
\end{align}
where $G$ is Newton's constant.
Therefore, the dissipation rate of GW energy $R_{\rm diss}$ is
\begin{align}
    R_{\rm diss}=\frac{\langle\Phi\rangle}{\rho_{\rm GW}} = 16\pi G \eta_{\rm eff}.
\end{align}
Assuming that a GW emitted at redshift $z_e$ propagates through a viscous fluid from its emission up to that time $t_0$, the total dissipation experienced by the GW, $\tau_{\rm diss}$, can be written as
\begin{align}
    \tau_{\rm diss}(f,t_e; t_0)&=\int^{t_0}_{t_e}dt' ~R_{\rm diss}(f,t')=16\pi G\int^{z_e}_{z_0}dz \frac{\eta_{\rm eff}(f,z)}{(1+z)H(z)}\notag\\[5pt]
    &=16\pi G\int^{z_e}_{z_0} \frac{dz}{(1+z)H(z)}\frac{\sqrt{mk_{\rm B}T(z)}}{\sigma_{\rm coll}(z)}\frac{1}{1+4\pi^2 (1+z)^2f^2\tau_{\rm coll}^2(z)},\label{eq:total dissipation}
\end{align}
where $\sigma_{\rm coll}$ represents the cross section of gas particles and $\tau_{\rm coll}$ is defined using $\sigma_{\rm coll}$ as $\tau_{\rm coll}(z)\equiv1/n(z)\sigma_{\rm coll}(z)v_{\rm th}(z)$.
Furthermore, noting the relation $d\tau_{\rm diss}/dt=R_{\rm diss}$ and $\Phi=16\pi G\eta_{\rm eff}\rho_{\rm GW}=R_{\rm diss}\rho_{\rm GW}$, we can obtain the following relation
\begin{align}
   \left.\frac{d\rho_{\rm GW}}{dt}\right|_{\rm diss}=-\Phi&=-\frac{d\tau_{\rm diss}}{dt}\rho_{\rm GW}\\[5pt]
    \Rightarrow\rho_{\rm GW}(t_0)&=\rho_{e}e^{-\tau_{\rm diss}(f,t_e; t_0)},\label{eq:dissipated energy}
\end{align}
where we neglect the dilution due to cosmic expansion, and LHS represents the GW energy density after accounting for the dissipation experienced up to that time $t_0$ or $z_0$, and $\rho_e$ represents the energy density of GW emitted at $t_e$ or $z_e$.
Since \eqref{eq:dissipated energy} provides a general relation for GW energy dissipation and is not restricted to monochromatic GW, we can apply this relation to the calculation of the stochastic GW spectrum from cosmic strings.

\subsection{Standard calculation method for GWs emitted by cosmic strings\label{sec:GW calculation method}}

Here we briefly review the standard method used to calculate the GW spectrum from cosmic string loops, following Refs.~\cite{Caldwell:1991jj,DePies:2007bm,Sanidas:2012ee,Sousa:2013aaa,Sousa:2016ggw} (see also Ref.~\cite{Schmitz:2024gds}).
For details on the dynamics of cosmic string networks, see Appendix~\ref{sec:dynamics of string networks}.
In the following, we simply assume the existence of cosmic strings without specifying their formation mechanism, introduce an effective reconnection probability, $P_{\rm loop}\le 1$, and focus on the GWs emitted by the cosmic string network.

GWs are predominantly produced by string loops.
Since loop production proceeds through the self-reconnection process, the resulting GW spectrum can be computed once the time evolution of the long-string network is determined from the VOS equations.

We first recall that the effect of string loop production is phenomenologically described by the loop production function $f(l_p, t')$ that appears in \eqref{eq:looppf}.
We assume that it exhibits scaling behavior of the form
$f(l_p, t') = f(l_p/t') / t'$.
Motivated by numerical simulations, we then adopt a monochromatic form: 
\begin{align}
    f(x)=\frac{\mathcal{F}}{f_r}\frac{\tilde{c}c_{\xi}}{\alpha}\delta(x-\alpha).
    \label{eq:alpha}
\end{align}
The phenomenological parameters $\mathcal{F}$ and $f_r$ correct deviations caused by idealized assumptions.
The factor $\mathcal{F}$ corrects for the fact that the true distribution is not perfectly monochromatic~\cite{Sanidas:2012ee,Blanco-Pillado:2013qja}.
The factor $f_r$ accounts for the suppression of loop production due to nonzero center-of-mass energy, which decreases with redshift~\cite{Vilenkin:2000jqa}. 
We expect the typical loop size $\alpha$ to be of order unity since the correlation length is of the order of the Hubble scale in the extended VOS model.
In our analysis, we take
$f_r=\sqrt{2}$, $\mathcal{F}=0.1$, and $\alpha =0.1$~\cite{Blanco-Pillado:2013qja,Sousa:2016ggw,Auclair:2019wcv}.

After their formation, the loop length $l(t)$ decreases as the loops emit GWs.
Its evolution equation is
\begin{equation}
 \frac{d l}{dt} = - \Gamma G \mu \,,
\end{equation}
where $\Gamma\simeq 50$ is a numerical factor~\cite{Vachaspati:1984gt,Burden:1985md,Garfinkle:1987yw,Blanco-Pillado:2017oxo}, and $\mu$ is the tension of cosmic string. 
The solution is
\begin{equation}
 l(t) = l_p - \Gamma G \mu (t-t_p) \,,
 \label{eq:lt}
\end{equation}
where $l_p$ and $t_p$ denote the loop length and cosmic time at the moment of formation, respectively.
Under the assumption of \eqref{eq:alpha}, the loop length at a later time $t$ has a one-to-one correspondence with its initial length $l_p$.

Using \eqref{eq:energyofone} with $R \ll H^{-1}$ and $k(1/\sqrt2)$ for small loops, the evolution equation for the energy density of loops is given by
\begin{align}
    \dot\rho_{\text{loop}}(l_p,t)=-3H \rho_{\text{loop}}(l_p,t) + P_{\rm loop}\frac{\rho (t)v(t)l_p}{L^2}f(l_p,t)\,,\label{evolution eq for string loops}
\end{align}
where $\rho_{\text{loop}}(l_p,t)$ denotes the energy density of loops at time $t$. 
Here, we consider $\rho_{\text{loop}}$ as a function of $l_p$.
The first term represents the dilution due to Hubble expansion, while the second term represents the source term arising from chopping long strings via self-intersections.
Solving this equation formally yields
\begin{align}
    \rho_{{\rm loop}}(l_p,t)=P_{\rm loop}\mu l_p\int^t_{t_{\rm PT}}dt'\left(\frac{a(t')}{a(t)}\right)^3\frac{v(t')}{(\gamma(t')\,t')^4}f(l_p,t')\,,
    \label{eq:rholoop for gw}
\end{align}
where we use $L(t') = \gamma(t') t'$, and the lower limit of the integral corresponds to the onset of string formation at $t_{\rm PT}$.

The number density of loops of length $l$ at a time $t$ is 
\begin{align}
    n_{\text{loop}}(l,t)dl = \frac{\rho_{\text{loop}}(l_p,t)}{\mu l_p}dl_p\label{nuber density of loop} .
\end{align}
If $h(f,l)$ denotes the GW spectrum emitted by a loop of length $l$, the total GW energy density emitted at time $t$ for fixed frequency $f$ is 
\begin{align}
    \int dl ~n_{\text{loop}}(l,t)  h(f,l) \,.
\end{align}
By integrating over all physical frequencies $f$ and time from the onset of string formation ($t=t_{\rm PT}$) to the present, accounting for redshifting, the present-day GW energy density becomes
\begin{align}
    \rho_{\text{GW}}(t_0)=\int^{t_0}_{t_{\rm PT}}dt'\left(\frac{a(t')}{a(t_0)}\right)^3\int df\int dl~n_{\text{loop}}(l,t')h\left(\frac{a(t_0)}{a(t')}f,l\right)\,, \label{GW energy density}
\end{align}
where $t_0$ denotes the present time.

The average GW power emitted per loop, $h(f,l)$, is given by
\begin{align}
    h(f,l)=G\mu^2\sum^{\infty}_{n=1}P_n\delta(f-f_n(l))\,,
    \label{spectrum of GW}
\end{align}
with
\begin{align}
      P_n &= \frac{\Gamma}{\zeta(\frac{4}{3})}n^{-\frac{4}{3}}\,,\\
      f_n(l)&=\frac{2n}{l} \qquad ~(n =1,2,\dots)\,,
\end{align}
where cusp emission is assumed to be the dominant GW emission process. 
Here $n$ denotes the harmonic mode and $\zeta$ is the Riemann zeta function.
Using the delta functions, the $l$-integration in \eqref{GW energy density} can be performed explicitly, yielding
\begin{align}
    \frac{d\rho_\text{GW}}{d\ln f}&=G\mu^2f\sum_{n=1}^\infty P_n \frac{2n}{f^2}\int^{z_{\rm PT}}_0\frac{dz}{H(z)(1+z)^6}n_{\text{loop}}\left(\frac{2n}{(1+z)f},t'(z)\right) \,,
    \label{eq:integrand}
\end{align}
where 
$z = a(t_0)/a(t') -1$ denotes the redshift, and $z_{\rm PT}$ is its value at $t = t_{\rm PT}$.

Finally, the present-day GW spectrum is given by 
\begin{align}
    \Omega_{\text{GW}}(f)&\equiv \frac{8\pi G}{3H_0^2} \frac{d\rho_{\text{GW}}}{d\ln f}\nonumber\\
    &=\frac{8\pi G^2}{3H_0^2} \mu^2f \sum_{n=1}^{\infty}c_{n} (f)P_n\,,
    \label{eq:GW density parameter}
\end{align}
with
\begin{align}
    c_{n}(f)=\frac{2n}{f^2}\int^{z_{\rm PT}}_0\frac{dz}{H(z)(1+z)^6}n_{\text{loop}} \left(\frac{2n}{(1+z)f},t'(z)\right)\,,\label{eq:c_n}
\end{align}
where $H_0$ is the Hubble parameter at present.

In computing the GW spectrum, VOS equations for $\gamma(t)$ (see Appendix.~\ref{sec:dynamics of string networks}), \eqref{evolution eq for string loops}, and \eqref{eq:GW density parameter} are solved numerically together with the Friedmann equation,
\begin{align}
\frac{1}{a}\frac{da}{dt} &= H_0 \left( \Omega_\Lambda + \Omega_m (1+z)^3 + \Omega_{\mathrm{rad}} \mathcal{G}(z)(1+z)^4 \right)^{1/2} \label{eq:Hubble}\\[6pt]
\mathcal{G}(z) &\equiv \frac{g_{*}(z)\, g_{s}^{4/3}(0)}{g_{*}(0)\, g_{s}^{4/3}(z)},
\end{align}
where $z$ is the redshift, $a(t)=1/(1+z)$ is the scale factor, $H_0 = 67.4 \, {\rm km/s/Mpc}$, $\Omega_\Lambda=0.685$, $\Omega_m=0.315$~\cite{Planck:2018vyg}, $\Omega_{\rm rad}=9.15 \times 10^{-5}$, and $g_*(z)$ and $g_s(z)$ are the effective numbers of relativistic degrees of freedom for energy and entropy density, respectively.


\section{GW spectrum from cosmic strings with dissipation \label{sec:ex cosmic string}}

\subsection{Formulation of GW spectrum with dissipation effect during Dark Ages}
Combining the Eqs.\eqref{eq:dissipated energy} and \eqref{eq:GW density parameter}, we can construct the dissipated GW spectrum.
However, to obtain the GW spectrum including dissipation, it is necessary to carefully account for when and by which medium the GWs are dissipated.

Specifically, we consider the case in which GWs are dissipated by neutral hydrogen during the Dark Ages.
In this case, the treatment depends on the epoch at which the GWs are emitted, and we distinguish the following three cases:
\begin{enumerate}[label=(\Roman*)]
    \item GWs emitted before the Dark Ages: $z_{\rm DA}^s \le z_e \le z_{\rm PT}$.
    \item GWs emitted during the Dark Ages: $z_{\rm DA}^f \le z_e \le z_{\rm DA}^s$.
    \item GWs emitted after the Dark Ages: $0\le z_e \le z_{\rm DA}^f$.
\end{enumerate}
where we set the redshift corresponding to the beginning and end of the Dark Ages to $z_{\rm DA}^s=1100$ and $z_{\rm DA}^f=30$, respectively.
In case (I), the GWs propagate through neutral hydrogen throughout the entire Dark Ages and therefore experience dissipation over the whole period.
In case (II), the GWs experience dissipation from neutral hydrogen only from the time of their emission until the end of the Dark Ages.
Finally, in case (III), the GWs are emitted after the Dark Ages and therefore do not experience any dissipation from neutral hydrogen during this epoch.

According to the three cases described above, we divide the total dissipation factor $\tau_{\rm diss}$ into three cases as follows:
\begin{align}
    \tau_{\rm diss}^{\rm I}(f)&=16\pi G\int^{z^s_{\rm DA}}_{z^f_{\rm DA}}dz \frac{\eta_{\rm eff}(f,z)}{(1+z)H(z)},\\[8pt]
    \tau_{\rm diss}^{\rm II}(f,z_e)&=16\pi G\int^{z_e}_{z^f_{\rm DA}}dz \frac{\eta_{\rm eff}(f,z)}{(1+z)H(z)},\\[8pt]
    \tau_{\rm diss}^{\rm III}&=0.
\end{align}
Furthermore, the integral in Eq.~\eqref{eq:c_n} can be regarded as an integral over the emission time of the GWs.
Therefore, corresponding to the three cases described above, we can decompose this integral into the following three parts in the calculation for the GW spectrum with dissipation effect:
\begin{align}
    \Omega_{\rm GW}^{\rm visc}(f)&=\frac{8\pi G^2}{3H_0^2}\mu^2f\sum_{n=1}^\infty P_n\notag\\
    \times&\lkk \int^{z^f_{\rm DA}}_0 dz~I_n(f,z)\cdot e^{-\tau^{\rm III}_{\rm diss}}+\int^{z_{\rm DA}^s}_{z_{\rm DA}^f}dz_{\rm e}~I_n(f,z_{\rm e})\cdot e^{-\tau^{\rm II}_{\rm diss}(f,z_e)} + \int^{z_{\rm PT}}_{z_{\rm DA}^s}dz~I_n(f,z)\cdot e^{-\tau^{\rm I}_{\rm diss}(f)} \rkk,\label{eq:DA disipated GW energy}
\end{align}
where we define $I_n(f,z)$ as 
\begin{align}
    I_n(f,z)=\frac{2n}{f^2}\frac{1}{(1+z)^6H(z)}n_{\rm loop}\lmk\frac{2n}{(1+z)f}, t'(z)\rmk.
\end{align}
The reduction in the present-day GW spectrum due to energy dissipation into neutral hydrogen, or more generally into a viscous fluid, $\Delta\Omega_{\rm diss}(f)$, can be written as
\begin{align}
    &\Delta\Omega_{\rm diss}(f)= \Omega_{\text{GW}}(f)-\Omega_{\rm GW}^{\rm visc}(f)\\[6pt]
    &=\frac{8\pi G^2}{3H_0^2}\mu^2f\sum_{n=1}^\infty P_n\lkk \int^{z_{\rm DA}^s}_{z_{\rm DA}^f}dz_{\rm e}~I_n(f,z_{\rm e}) \lmk1-e^{-\tau^{\rm II}_{\rm diss}(f,z_e)}\rmk + \int^{z_{\rm PT}}_{z_{\rm DA}^s}dz~I_n(f,z)\lmk 1-e^{-\tau^{\rm I}_{\rm diss}(f)}\rmk \rkk\\[6pt]
    &\approx\frac{8\pi G^2}{3H_0^2}\mu^2f\sum_{n=1}^\infty P_n\lkk \int^{z_{\rm DA}^s}_{z_{\rm DA}^f}dz_{\rm e}~I_n(f,z_{\rm e}) \tau^{\rm II}_{\rm diss}(f,z_e) + \int^{z_{\rm PT}}_{z_{\rm DA}^s}dz~I_n(f,z){\tau^{\rm I}_{\rm diss}(f)} \rkk,
\end{align}
where the approximation in the last line is valid only when $\tau_{\rm diss}\ll 1$.
In what follows, we refer to $\Delta\Omega_{\rm diss}(f)$ as the dissipated GW energy spectrum.
Based on the above formulation, by calculating $\Omega_{\rm GW}$ and $\Delta \Omega_{\rm diss}$, we can obtain the GW spectrum including the dissipation effect, as well as the reduction in the spectrum due to energy dissipation into neutral hydrogen during the Dark Ages.

\begin{figure}
    \centering
    \includegraphics[width=0.9\linewidth]{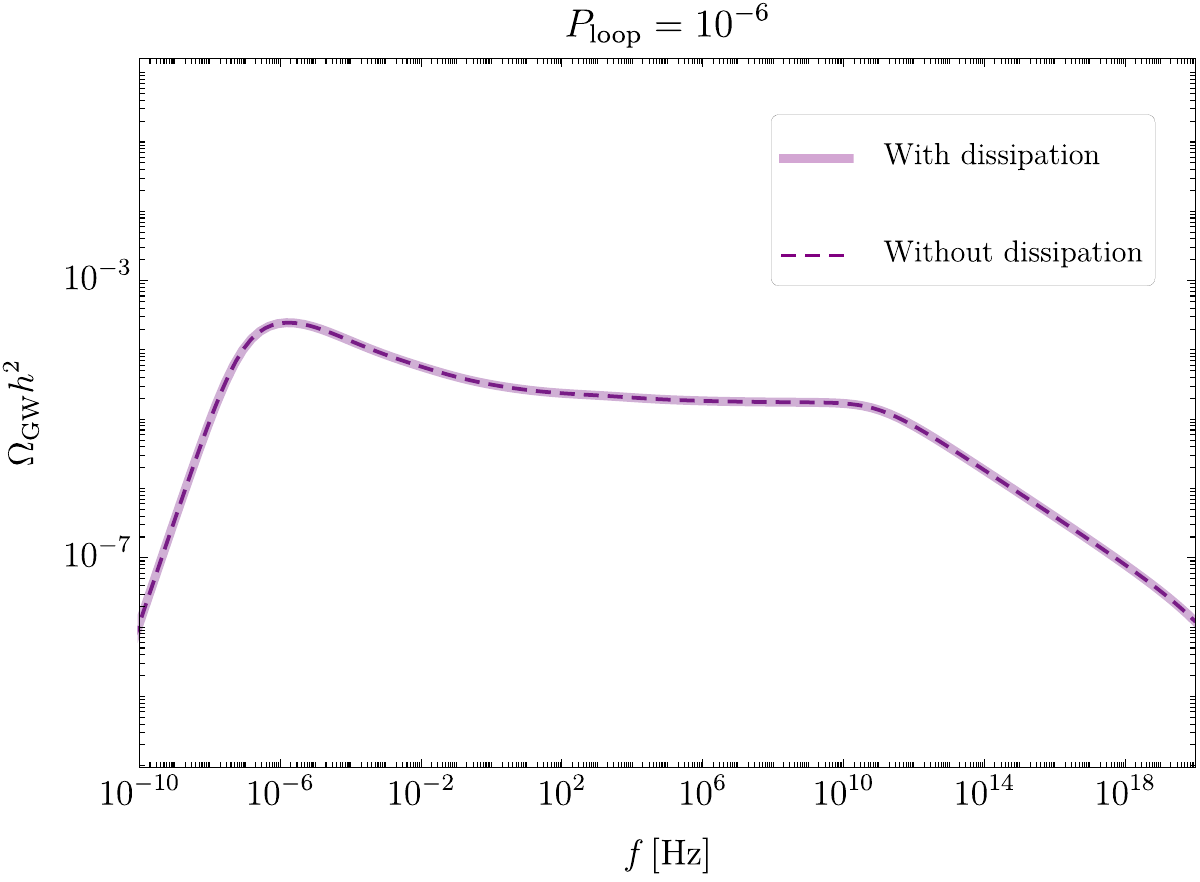}
    \caption{GW spectrum from cosmic strings with and without dissipation effect for $P_{\rm loop}=10^{-6}$ and $G\mu=10^{-12}$.
    As can be seen from the discussion in Sec.~\ref{sec:numerical ex}, including the dissipation effect during Dark Ages does not significantly alter the GW spectrum, and the spectra with and without dissipation almost completely overlap, making their difference visually indistinguishable.
    The spectrum exhibit a plateau in the middle part of the frequency range shown in the figure because the cosmic string networks follows the scaling during RD era.}
    \label{fig:viscGWspectrum}
\end{figure}

\subsection{Analytical behavior of dissipated GW energy spectrum}

In general, the GW spectrum of cosmic strings exhibits a plateau, as shown in Fig.\ref{fig:viscGWspectrum}, because in the Radiation dominant era and scaling regime, the integrand in Eq.\eqref{eq:integrand} is proportional to $f$, and the frequency dependence, therefore, cancels out in the overall expression.
In this frequency region, the frequency dependence of dissipated GW energy spectrum $\Delta \Omega_{\rm diss}(f)$ only comes
from the dissipation factor $\tau_{\rm diss}(f)$.
In the same way as we derived Eq.~\eqref{eq:eta freq dependence}, $\tau_{\rm diss}(f)$ is proportional to $f^{-2}$ when $(1+z)f\tau_{\rm coll}\gg 1$, and frequency dependence disappears when $(1+z)f\tau_{\rm coll}\ll 1$.
Therefore, if we assume the RD era and cosmic string networks obey the scaling law completely, we can expect that the dissipated GW energy spectrum $\Delta \Omega_{\rm diss}(f)$ exhibits frequency dependence as $\propto f^{-2}$ in the high frequency region and $\propto f^0$ in the low frequency region,
\begin{align}
    \lmk \Delta\Omega_{\rm diss} h^2 \rmk^{\rm (scaling, \, RD)} \propto 
     \Omega_{\rm rad} \sqrt{G\mu} \dfrac{P_{\rm loop} }{ \gamma_{\rm s}^4}\times
    \begin{cases}
       \dfrac{1}{\sigma_{\rm coll}} \,, & f\tau_{\rm coll}\ll 1 \\[12pt]
        \dfrac{\sigma_{\rm coll}}{f^2}\,, & f\tau_{\rm coll}\gg1,
    \end{cases}
    \label{eq:Omegadiss scaling}
\end{align}
where $\gamma_s$ is the scaling solution of the VOS equation (see Appendix~\ref{sec:dynamics of string networks}), and we also assumed that the cross section $\sigma_{\rm coll}$ is time independent.
From this expression, we can further see that a smaller cross section becomes more important in the low frequency regime, whereas a larger cross section becomes more important in the high frequency regime.
To understand this $\sigma_{\rm coll}$ dependence, we have to comprehend the two roles of collisions.
The first role is the thermalization of anisotropic velocity perturbations due to GWs.
The second is the prevention of the momentum transport that is necessary for shear viscosity.
In the low frequency region $f\tau_{\rm coll}\ll1$, collisions work as an obstruction to momentum transport, resulting in a lowering of viscosity.
Therefore, as $\sigma_{\rm coll}$ increases, the dissipated energy decreases in the low frequency region.
On the other hand, in the high frequency region $f\tau_{\rm coll}\gg1$, collisions work as a facilitation for the thermalization of anisotropic perturbations.
If $\sigma_{\rm coll}=0$ in this regime, the anisotropic velocity perturbation generated by GWs returns to the original state without converting the GW energy to viscous fluid or gas. 
Therefore, as $\sigma_{\rm coll}$ increases, the dissipated energy also increases in the high frequency region.

In the actual GW spectrum, however, contributions from cosmological epochs other than the RD era are also present, and the RD era itself has a finite duration.
Therefore, the spectrum is not always flat.
Since the contribution from the RD era becomes dominant in the high frequency region of the spectrum, the frequency dependence of the dissipated GW energy spectrum, $\Delta \Omega_{\rm diss}(f)$, approaches the $f^{-2}$ shown in Eq.~\eqref{eq:Omegadiss scaling}, or an even steeper scaling, at high frequencies.
At lower frequencies, however, the frequency dependence gradually deviates from this behavior.
In the low frequency region, we approximate the GW spectrum from cosmic strings $\Omega_{\rm GW}(f)\propto f^\beta$ with $\beta>0$, while the dissipation factor $\tau_{\rm diss}(f,z)$ becomes independent of frequency.
Neglecting the frequency dependence arising from the emission history for this qualitative discussion, we expect $\Delta\Omega_{\rm diss}(f)$ to scale approximately as $f^\beta$.
Taking the above considerations into account, we expect that the $\Delta\Omega_{\rm diss}(f)$ reaches its maximum around a characteristic frequency $f_{\rm max}$, which can be roughly estimated as
\begin{align}
    f_{\rm max}\sim\Min[f^{\rm peak}, f^{\rm crit}],
\end{align}
where $f^{\rm peak}$ is defined as the frequency at which the GW spectrum $\Omega_{\rm GW}h^2(f)$ takes its maximum value, and $f^{\rm crit}$ defined as $f^{\rm crit}\sim 1/\tau_{\rm coll}$ characterizes the transition between the low- and high-frequency regime.
Here, we neglect the redshift dependence of $f^{\rm crit}$ for this qualitative discussion.
At sufficiently higher frequencies, as shown in Fig.~\ref{fig:viscGWspectrum}, the GW spectrum deviates from the flat spectrum and gradually decreases as $\Omega_{\rm GW}(f) \propto f^{-\gamma}$ with $\gamma>0$ for a different reason.
The GW spectrum at sufficiently high frequencies is dominated by the contribution from cosmic string loops formed in the early universe.
At such early times, shortly after comsic string formation, the string network has not yet reached the scaling regime, and loop production is therefore suppressed, resulting in a suppression of the GW spectrum at sufficiently high frequencies.
\footnote{Consequently, the later the string network reaches the scaling regime, the lower the frequency at which the high-frequency suppression of the GW spectrum begins \cite{Nakamura:2025ptd}.}
Therefore, at sufficiently high frequencies, the dissipated GW energy spectrum $\Delta\Omega_{\rm diss}(f)$ scales as $f^{-(2+\gamma)}$, and the high-frequency falloff becomes steeper.

Although $\Delta \Omega_{\rm diss}$ has a maximum value, a simple analysis shows that its effect is very small in the expanding universe (see also Ref.~\cite{Saikawa:2018rcs}).
In the expanding universe, we can obtain the following equation of motion for GWs $h_{ij}$ with viscous dissipation,
\begin{align}
    \ddot{h}_{ij}+(3H+16\pi G\eta)\dot{h}_{ij}+\frac{k^2}{a^2}h_{ij}=0.
\end{align}
Therefore, using the fact that the viscosity $\eta$ can be written as $\eta\sim \rho\tau$, as in Eq.~\eqref{eq:standard viscosity}, ratio of viscous damping to the Hubble damping can be expressed as 
\begin{align}
    \frac{16\pi G\eta}{3H}=\frac{2\eta H}{\rho_{\rm crit}}\sim \frac{\rho_{H}}{\rho_{\rm crit}}\cdot\frac{\tau_{\rm coll}}{H^{-1}},
\end{align}
where $\rho_{\rm H}\sim n_{\rm H}k_{\rm B}T$ denotes the thermal energy density of neutral hydrogen, and $\rho_{\rm crit}=3H^2/8\pi G$ is the critical energy density.
Viscous dissipation is effective when the fluid approximation is valid, which requires the constituent particles of the fluid to undergo sufficiently frequent scatterings within a Hubble time.
This condition corresponds to $\tau_{\rm coll}/H^{-1}\ll 1$.
Conversely, although increasing $\tau_{\rm coll}$ would formally enhance viscous dissipation relative to Hubble friction, the fluid approximation eventually breaks down in the regime $\tau_{\rm coll}/H^{-1}\gg 1$, and the effect of viscous dissipation is consequently suppressed.
we thus conclude that the effect of viscous dissipation is small in the expanding universe.

\subsection{Numerical Example: dissipation during Dark Ages\label{sec:numerical ex}}
We have to provide specific forms for the number density of neutral hydrogen $n_{\rm H}(z)$, the temperature of neutral hydrogen $T(z)$, and the cross section $\sigma_{\rm coll}(z)$ that appear in \eqref{eq:total dissipation} to calculate $\Omega_{\rm GW}^{\rm visc}(f)$ numerically.

Neglecting the contribution of heavy elements to the present-day baryon abundance, the number density can be expressed as 
\begin{align}
n_{\rm H}(z)=\frac{(1-Y_{\rm He})\Omega_b\rho_{c,0}}{m_{\rm H}}(1+z)^3.
\end{align}
where $Y_{\rm He}$, $\Omega_b$, $\rho_{c,0}$, $m_{\rm H}$ are the helium mass fraction, baryon density parameter, critical density, and mass of hydrogen, respectively.
These quantities take the following values \cite{Planck:2018vyg, ParticleDataGroup:2024cfk}:
\begin{align*}
    Y_{\rm He}&=0.245,\\[5pt]
    \Omega_b&=4.92\times 10^{-2},\\[5pt]
    \rho_{c,0}&=\frac{3H_0^2}{8\pi G}=3.68\times 10^{-47}\GeV^4,\\[5pt]
    m_{\rm H}&= 0.939\GeV.
\end{align*}
For simplicity, we consider only the effect of cosmic expansion on the gas temperature and neglect, for the moment, the temperature increase due to GW dissipation.
This approximation is justified as long as the dissipation effect is sufficiently small.
More specifically, denoting the redshift at which the gas thermally decouples from the CMB photons by $z_{\rm th}=150$, we model the gas temperature as follows:
\begin{align}
T_{\rm gas}(z)=
\begin{cases}
T_{\gamma,0}(1+z), & z\ge z_{\rm th},\\[6pt]
T_{\gamma,0}\dfrac{(1+z)^2}{1+z_{\rm th}}, & z<z_{\rm th}.
\end{cases}
\end{align}
where $T_{\gamma,0}$ is the present CMB temperature and $T_{\gamma,0}\simeq 2.725~\rm K$.
Finally, for the collision cross section $\sigma_{\rm coll}(z)$, we again adopt a simple approximation.
We model neutral hydrogen atoms during the Dark Ages as spheres with a radius equal to the Bohr radius $\simeq 5.29\times 10^{-11}~{\rm m}$ and assume that their collision cross section is given by the following constant value:
\begin{align}
    \sigma_{\rm coll}(z)\simeq 10^{-19}~{\rm m^2}.
\end{align}
Using the quantities specified above, we can numerically evaluate Eq.~\eqref{eq:total dissipation} to obtain $\tau_{\rm diss}$.
We then use the resulting $\tau_{\rm diss}$ to perform the integral in Eq.~\eqref{eq:DA disipated GW energy}, thereby obtaining the GW spectrum from cosmic strings, including the effect of viscous dissipation.

\begin{figure}
    \centering
    \begin{minipage}{0.48\linewidth}
         \includegraphics[width=\linewidth]{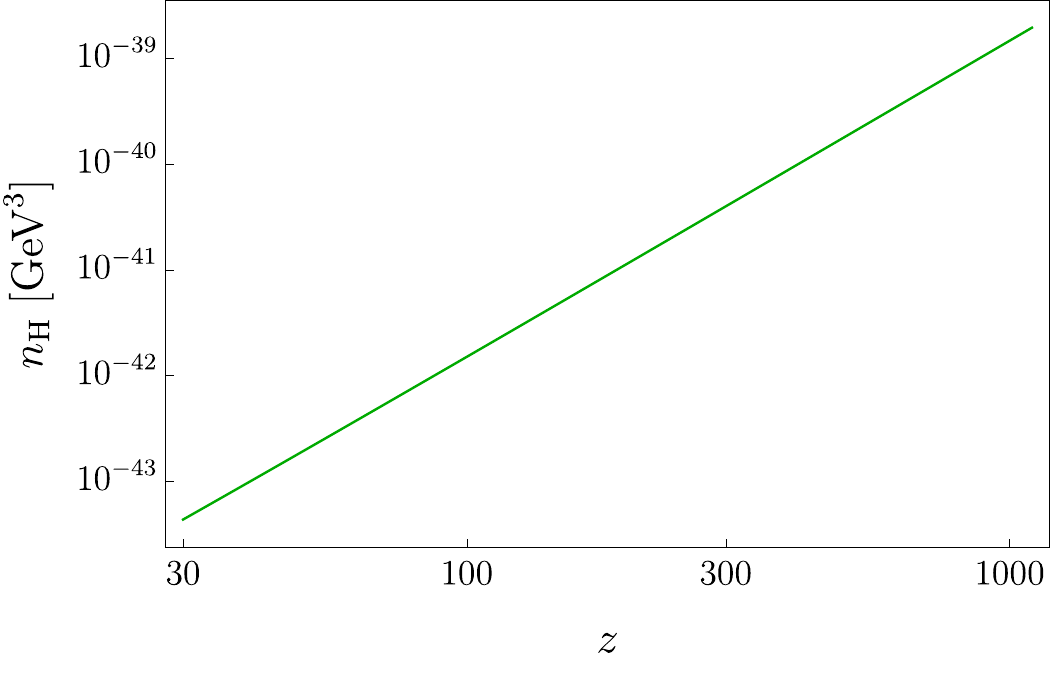}
    \end{minipage}
    \quad
    \begin{minipage}{0.48\linewidth}
         \includegraphics[width=\linewidth]{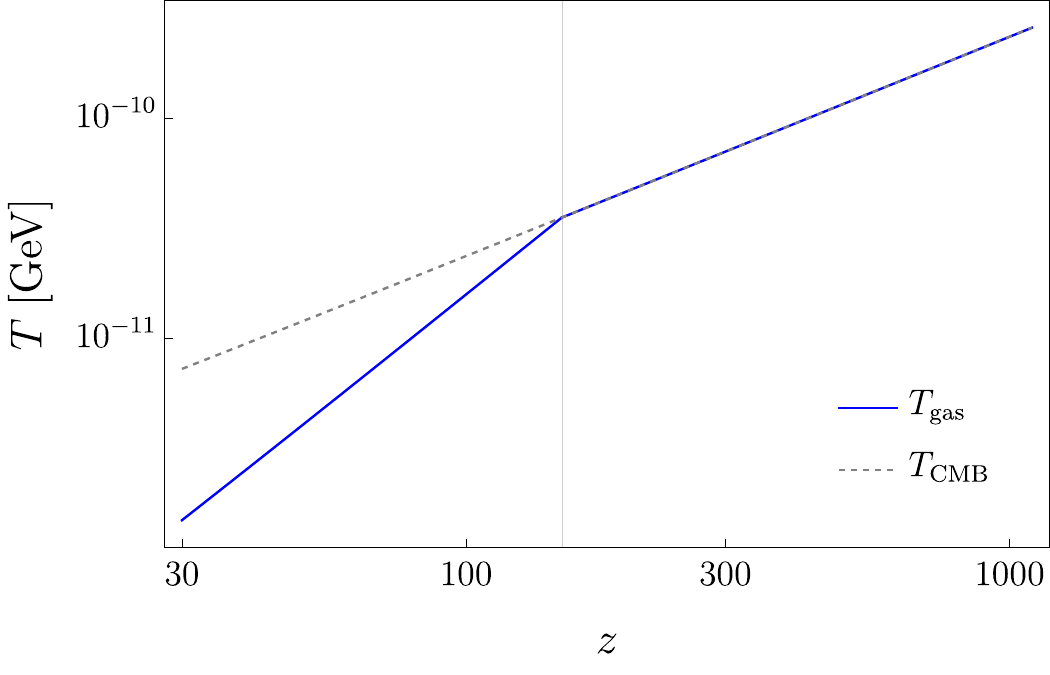}
    \end{minipage}
    \caption{Left: Time evolution of the number density of neutral hydrogen during Dark Ages. 
    Right: Time evolution of the temperature of neutral hydrogen gas during Dark Ages.
    For the temperature evolution, the change in slope at $z_{\rm th}=150$ corresponds to the thermal decoupling of the neutral hydrogen gas from the CMB photons.}
    \label{fig:density and temperature}
\end{figure}

\begin{figure}
    \centering
    \includegraphics[width=0.8\linewidth]{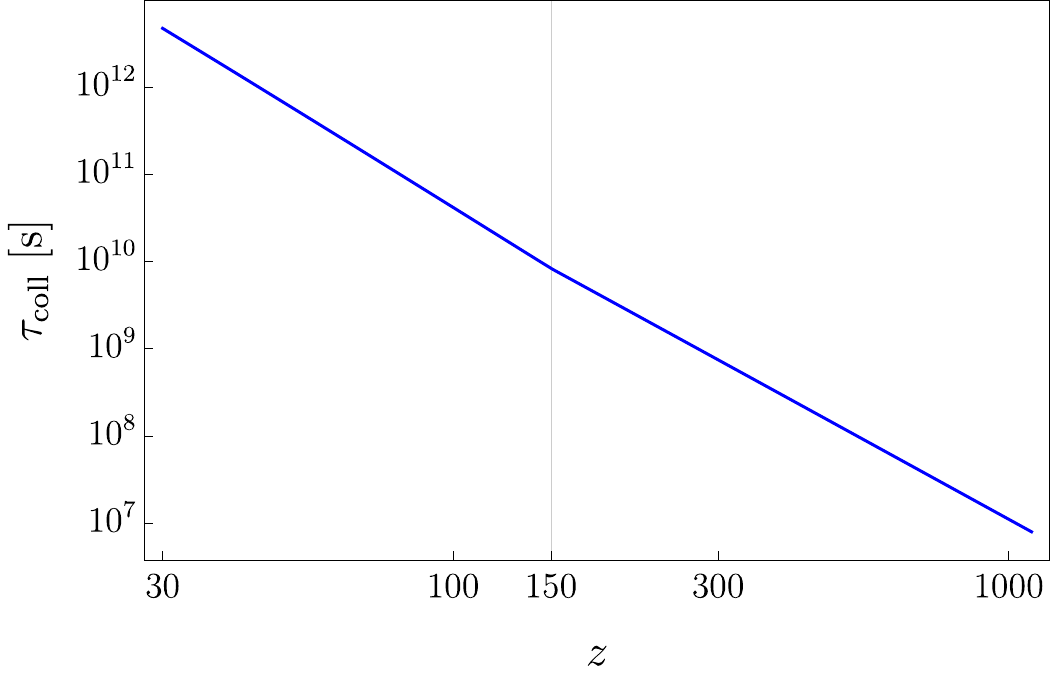}
    \caption{Time evolution of $\tau_{\rm coll}$. we can see that $f_{\rm crit}=1/\tau_{\rm coll}$ remains approximately below $10^{-7}\Hz$ throughout the Dark Ages.}
    \label{fig:taucoll}
\end{figure}

\begin{figure}
    \centering
    \includegraphics[width=0.9\linewidth]{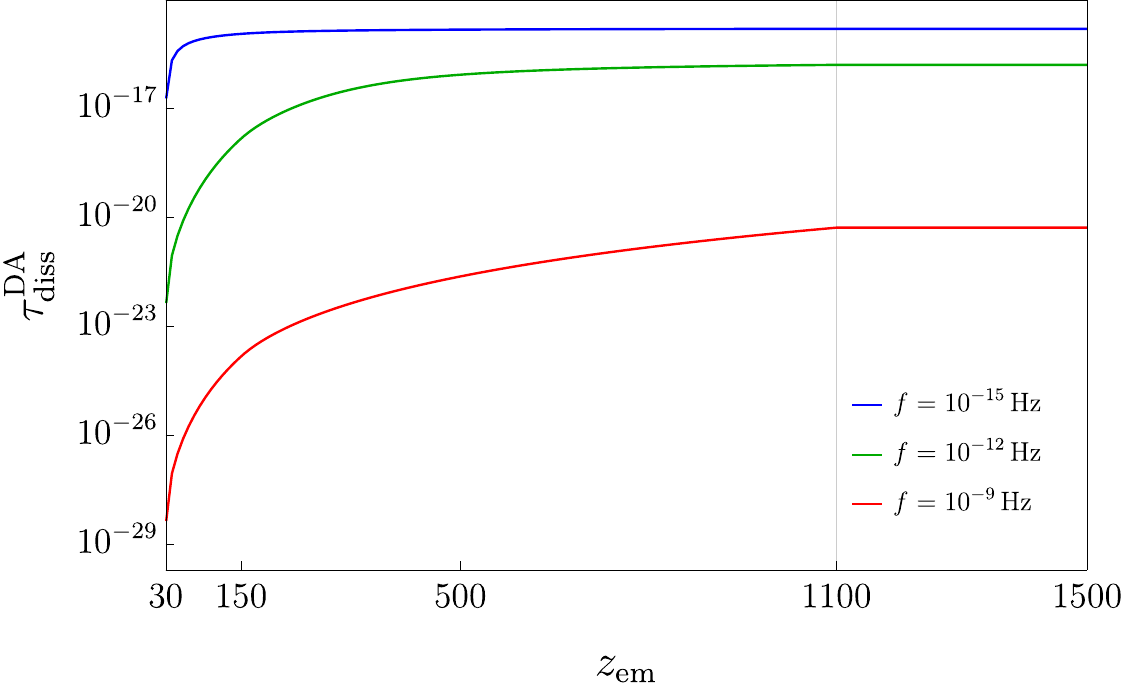}
    \caption{Plot of total dissipation factor, $\tau_{\rm diss}^{\rm DA}$, for GWs propagating through neutral hydrogen during Dark Ages, as a function of emission redshift $z_{\rm em}$, for GW frequencies of $f=10^{-15}$, $10^{-12}$, $10^{-9}\Hz$}
    \label{fig:taudissDA}
\end{figure}

We show the redshift evolution of temperature $T(z)$ and the number density of neutral hydrogen gas $n_{\rm H}(z)$ in Fig.~\ref{fig:density and temperature}, as well as the mean free time $\tau_{\rm coll}$ as a function of $z$ in Fig.~\ref{fig:taucoll}. 
Furthermore, we show the numerical result of $\tau_{\rm diss}(f,z_{\rm em})$ at several frequencies, $f=10^{-15}, 10^{-12}, 10^{-9}\Hz$ in Fig.~\ref{fig:taudissDA}.
It can be seen that the total dissipation remains constant for GWs emitted before  the Dark Ages, while it gradually decreases with later emission times for GWs emitted during the Dark Ages.
This decrease becomes more gradual at lower GW frequencies.
Ultimately, the total dissipation $\tau^{\rm DA}_{\rm diss}$ vanishes at redshifts below $z=30$.

\begin{figure}
    \centering
    \includegraphics[width=0.8\linewidth]{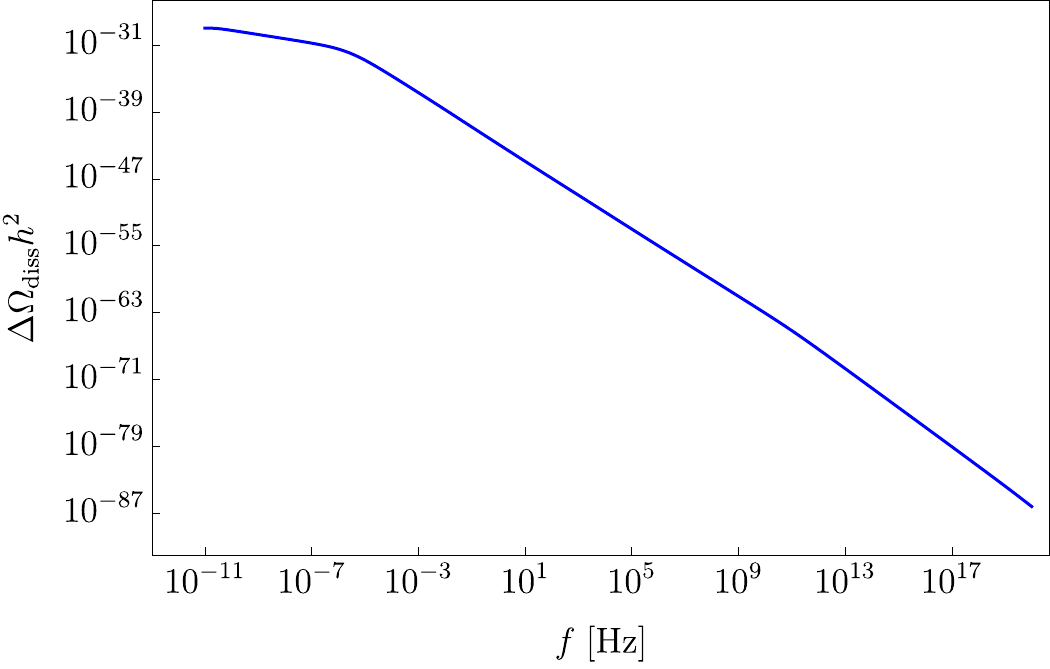}
    \caption{Reduction in the present-day GW spectrum from cosmic strings due to energy dissipation into neutral hydrogen during the Dark Ages.}
    \label{fig:DeltaOmega}
\end{figure}

\begin{figure}
    \centering
    \includegraphics[width=0.85\linewidth]{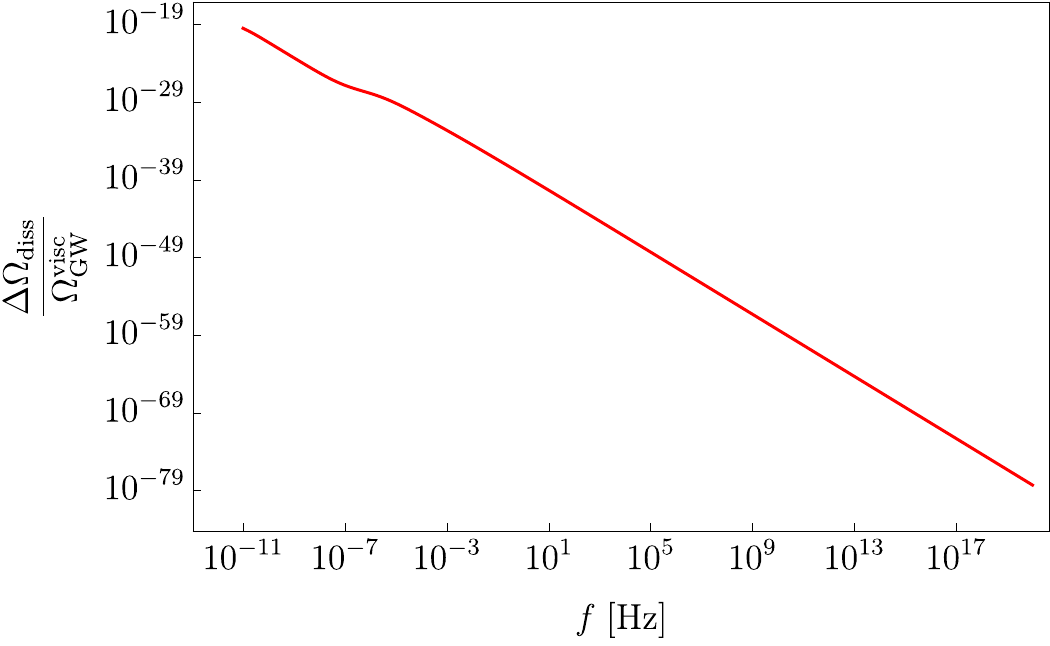}
    \caption{Fractional reduction in the present-day GW spectrum from cosmic strings, $\Delta\Omega_{\rm diss}(f)/\Omega_{\rm GW}^{\rm visc}(f)$, due to viscous dissipation by neutral hydrogen during the Dark Ages.}
    \label{fig:DeltaRatio}
\end{figure}

We also show in Fig.~\ref{fig:DeltaOmega} and Fig.~\ref{fig:DeltaRatio} the frequency dependence of the dissipated GW energy spectrum $\Delta\Omega_{\rm diss}(f)$ and the fractional reduction in the GW spectrum $\Delta\Omega_{\rm diss}(f)/\Omega^{\rm visc}_{\rm GW}(f)$, respectively.
As we discussed above, $\Delta\Omega_{\rm diss}(f)$ scales as $\propto f^{-2}$ in the frequency range between approximately $10^{-6}\Hz$ and $10^{11}\Hz$ since this region corresponds to the plateau in $\Omega^{\rm visc}_{\rm GW}(f)$.
However, $\Delta\Omega_{\rm diss}(f)$ scales as $\propto f^{-2/3}$ below this frequency range and as $\propto f^{-7/3}$ above it. 
In our case, we consider cosmic string network characterized by single reconnection probability $P_{\rm loop}$ and, based on the Ref.~\cite{Yamada:2022imq}, $f^{\rm peak}$ and $(\Omega_{\rm GW}h^2)^{\rm peak}$ are given by 
\begin{align}
    (\Omega_{\rm GW}h^2)^{\rm (peak)}&\simeq 2.5\times 10^{-10} \times P_{\rm loop}^{-1}\lmk\frac{G\mu}{10^{-12}}\rmk^{1/2},\\[5pt]
    f^{\rm peak}&\simeq 1.9\times 10^{-6}\Hz\times \lmk\frac{10^{-12}}{G\mu}\rmk.\label{eq:fpeak}
\end{align}
Since the frequency at which the original GW spectrum $\Omega_{\rm GW}(f)$ reaches its maximum is approximately $\sim 10^{-6}\Hz$ and $\tau_{\rm coll}$ rarely falls below $10^6~{\rm s}$ during the Dark Ages, we can see that $f^{\rm crit}\sim 1/\tau_{\rm coll}$ is generally smaller than $f^{\rm peak}$ in this case.
Therefore, the dissipated GW energy spectrum, $\Delta\Omega_{\rm diss}$, is expected to reach its maximum at a frequency lower than the frequency range shown in Fig.~\ref{fig:DeltaOmega}.

We can see that energy dissipation strongly depends on frequency, as the dissipation ratio can differ by as much as 60 orders of magnitude between low and high frequencies, with dissipation becoming increasingly suppressed at higher frequencies.
This frequency dependence can be understood intuitively.
At high-frequencies, the GW oscillation timescale is much shorter than the relaxation timescale of the anisotropic stress.
Consequently, GW-induced deformation reverses repeatedly before collisions can efficiently thermalize the induced anisotropy, suppressing irreversible energy transfer to the gas.
Therefore, the net change in energy between before and after the collision gradually approaches zero.
More simply, this can be understood from the fact that the fluid approximation becomes less valid as the frequency increases.
The slopes of the dissipated GW energy spectrum $\Delta\Omega_{\rm diss}$ and the dissipation ratio $\Delta\Omega_{\rm diss}/\Omega_{\rm GW}^{\rm visc}$ change around $f^{\rm peak}$ given by \eqref{eq:fpeak}.
Although the dissipation becomes larger at lower frequencies, it remains extremely small even in this regime.
Therefore, viscous dissipation during the Dark Ages induces only an extremely small modification to the GW spectrum.
To observationally detect this dissipation effect, one would need to measure the GW spectrum with a relative precision better than one part in $10^{20}$.

\section{Conclusion and Discussion\label{sec:conclusion}}
We developed a method for calculating the GW spectrum continuously emitted from cosmic strings while incorporating the cumulative effects of dissipation experienced during their propagation to the present. 
As an example, we considered dissipation through neutral hydrogen during the Dark Ages and demonstrated a numerical calculation of the GW spectrum, adopting the relaxation-time approximation to describe the dissipation of GWs emitted by cosmic strings.
In this case, we find that the resulting spectrum remains almost unchanged, with the relative change due to dissipation, $\Delta\Omega_{\rm diss}/\Omega_{\rm GW}$, being at most of order $10^{-20}$ within the frequency range investigated.
Therefore, detecting this dissipation effect would require extremely high observational precision.

Compared with previous studies~\cite{Chluba:2014qia, Fanizza:2025ykc}, our calculation can apply to GWs that are continuously emitted by a source rather than primordial GWs from inflation.
As an example, we consider GW emission from cosmic string networks and show the frequency dependence of the reduction in the present-day GW spectrum, $\Delta\Omega_{\rm diss}(f)$, due to viscous dissipation by neutral hydrogen during the Dark Ages.
In particular, assuming that the network fully follows the scaling solution, we show that the frequency dependence scales as $\propto f^{-2}$ in the sufficiently high frequency regime and as $\propto f^0$ in the sufficiently low frequency regime.
The former behavior arises because the effective viscosity $\eta_{\rm eff}$ is suppressed when the GW oscillation timescale becomes shorter than the collision timescale, while the latter reflects the fact that the fluid approximation holds at low frequencies where the viscosity coefficient becomes independent of frequency.
Furthermore, we found that the dissipation scales as $\propto \sigma_{\rm coll}$ in the high frequency regime, whereas it scales as $\propto \sigma^{-1}_{\rm coll}$ in the low frequency regime, where $\sigma_{\rm coll}$ denotes the scattering cross section of the viscous fluid responsible for the dissipation.
This difference arises because, at high frequencies, collisions relax anisotropies in the velocity distribution and convert the energy transferred from GWs into the internal energy of the fluid.
At low frequencies, on the other hand, collisions suppress momentum transport and thereby reduce the shear viscosity.

The dissipation effect can be incorporated simply by multiplying the contribution to the GW spectrum at each emission time by the dissipation factor $e^{-\tau_{\rm diss}}$ and integrating over the emission time, without substantially modifying the existing calculation method.
Therefore, the method introduced in this work can be straightforwardly applied to other sources of stochastic GW backgrounds, such as domain walls~\cite{Kawasaki:2011vv, Hiramatsu:2013qaa, Gruber:2024pqh}.
In particular, since the method proposed in this work does not directly rely on solving the linearized Einstein equations or the Boltzmann equation, it is well suited to conventional calculations of GW spectra that do not explicitly track the amplitudes of individual emitted GWs.
We can also apply this method to GW dissipation by the plasma before recombination.
Although GW dissipation by neutral hydrogen during the Dark Ages was found to be extremely small, this does not necessarily imply that viscous dissipation is negligible throughout cosmic history.
In particular, the photon-baryon plasma before recombination provides a different physical environment, where photon-electron scattering gives rise to shear viscosity through the finite mean free path of photons, as discussed in \cite{Fanizza:2025ykc}.
Even in this case, the fractional energy loss of GWs is expected to remain much smaller than unity.

Investigating how GW dissipation depends on the properties of the dissipative medium is left for future work.
This includes exploring the possibility that dark matter or dark energy may also act as a dissipative medium.
Furthermore, it would be interesting to estimate the amount of energy transferred to the dissipating fluid, such as neutral hydrogen, and to investigate whether the resulting heating could produce any observable electromagnetic signatures.
We leave a detailed investigation of such observational consequences for future work.

\appendix

\section{Dynamics of cosmic string networks\label{sec:dynamics of string networks}}
To obtain the GW spectrum from cosmic string networks, we must calculate the evolution of string networks.
The statistical properties of cosmic string networks can be studied using the VOS model, which describes the time evolution of the energy density of long strings, $\rho$, and the root-mean-square velocity of long string segments, $v$.
In this section, we review this statistical model to study the statistical evolution of string networks.
For further details, see \cite{Nakamura:2025ptd, Yamada:2022imq}.

\subsection{Extended VOS model}\label{sec:Extended VOS model}

The evolution of the energy density and the velocity of long cosmic strings can be formally written as~\cite{Avgoustidis:2007aa,Avgoustidis:2009ke,Pourtsidou:2010gu}:
\begin{align}
     \dot{\rho} &= -2H(1+v^2)\rho + \lmk \dot{\rho} \rmk_{\rm loop} \,,
     \label{eveq d origin}
\\
    \dot{{v}} &= (1-{v}^2)\left(\frac{k(v)}{R}-2H{v} \right),
    \label{eveq of vel}
\end{align}
where $H$ is the Hubble parameter and $R$ denotes the average radius of curvature of strings.
The momentum parameter $k(v)$ is given by an analytic fit to simulation data~\cite{Martins:2000cs}:
\begin{align}
    k(v)&=\frac{2\sqrt{2}}{\pi}\frac{1-8v^6}{1+8v^6} \,.
    \label{momentum parameter}
\end{align}

In Eq.~\eqref{eveq d origin}, the first term represents the dilution of energy density due to Hubble expansion, $(\dot{\rho})_{\rm loop}$ accounts for energy loss via loop formation.
In Eq.~\eqref{eveq of vel}, the term proportional to $1/R$ represents acceleration due to string curvature, the term with $H$ accounts for Hubble damping.

It is convenient to introduce the inter-string distance $L$.
For a moving string segment occupying a volume $L^3$, the energy density of long strings can be expressed as
\begin{align}
\rho = \frac{\mu L}{L^3}=\frac{\mu}{L^2},
\label{eq:rhotoL}
\end{align}
where $\mu$ is the string tension.
Here, this relation follows from the fact that the typical length of a long string contained within a volume $L^3$ is of order $L$, and hence its energy can be written as $\mu L$.

Since the curvature radius $R$ and the correlation length $\xi$ are expected to be comparable, we set $R=\xi$ throughout our analysis.

\subsection{Self-interaction and loop production rate and GW emission}
\label{sec:VOS and GW}

GWs from cosmic strings are generated through the dynamics of small string loops.
In the VOS model, the energy of long strings is transferred to the energy of the small string loops, whose lengths are shorter than the Hubble length, through self-intercommutation events.
By denoting this effect by $\lmk \dot{\rho} \rmk_{\rm loop}$, we can obtain \eqref{eveq d origin}.

Following the formulation in Ref.~\cite{Nakamura:2025ptd}, the energy loss through loop formation, $\lmk \dot{\rho} \rmk_{\rm loop}$, can be estimated as follows:
\begin{align}
    \lmk \dot{\rho} \rmk_{\rm loop} &= -(\text{effective reconnection probability})\nonumber\\
    &~~~\times(\text{energy of one generated loop})\nonumber\\
    &~~~\times(\text{number of strings that collide with one straight section per unit time})\nonumber\\
    &~~~\times(\text{number of straight sections per unit volume}).
\end{align}
Each factor can be evaluated as described below.

First, regarding the energy of one generated loop,
we introduce the loop production function $f(l,t)$, which specifies the distribution of loop lengths at time $t$ and allow us to describe the number of loops with lengths in the range $(l, l+dl)$ per reconnection event as $f(l,t)dl$.
Hence, the typical energy of a loop generated per event can be written as
\begin{align}
    (\text{energy of one generated loop}) &= 
    \mu\int^{\infty}_0 l' f(l',t) dl' \label{eq:looppf}\\
    &\equiv \tilde{c} \mu\xi \,,
    \label{eq:energyofone}
\end{align}
where $\tilde{c}$ is referred to as the loop-chopping efficiency parameter, and this is constant.

Next, regarding the number of straight string segments per unit volume,
assuming that each straight segment has a typical length of order the correlation length $\xi$, their number density can be written as follows:
\begin{align}
    (\text{number of straight sections per unit volume}) = \frac{\rho}{\mu\xi} = \frac{\mu}{L^2}\frac{1}{\mu\xi}=\frac{1}{\xi L^2}.
    \label{eq:numberof1}
\end{align}

Finally, regarding the number of strings colliding with a straight section per unit time,
the typical separation between straight sections is smaller than $\xi$. 
Therefore, within a time interval $\xi/v$, a straight section can encounter other sections contained within a volume of order $\xi^3$.
Since the number density of straight sections is $1/(\xi L^2)$, the number of strings colliding with the section during this interval is approximately $\xi^3/(\xi L^2)$.
As a result, the number of collisions per unit time for a single straight section can be written as follows:
\begin{align}
    &(\text{number of strings colliding with one straight section per unit time}) =\frac{\xi^3}{\xi L^2} \frac{v}{\xi}=\frac{\xi v}{L^2}\,.
    \label{eq:numberof2}
\end{align}

Combining \eqref{eq:energyofone}, \eqref{eq:numberof1}, and \eqref{eq:numberof2}, 
the energy loss rate due to loop production can be written as
\begin{align}
     \lmk \dot{\rho} \rmk_{\text{loop}} &=-P_{\rm loop} \tilde{c} \mu\xi \frac{1}{\xi L^2} \frac{\xi v}{L^2}\nonumber\\
     &=-P_{\rm loop}\tilde{c}v\rho\Big(\frac{\xi}{L^2}\Big)\,,
     \label{eq:rholoop}
\end{align}
where $P_{\rm loop}$ denotes the effective reconnection probability for self-intercommutation.
%
For a reconnection probability of order unity, the two characteristic length scales can be taken to be comparable, $\xi\simeq L$, so that extended VOS equations reduce to the conventional VOS equations.
On the other hand, for a small reconnection probability, the extended VOS model consistently accounts for the resulting difference between these two length scales, in agreement with numerical simulations~\cite{Martins:2005es,Avgoustidis:2005nv}.


\subsection{Explicit form of the Extended VOS equations}
\label{sec:summaryVOS}

Substituting Eq.~\eqref{eq:rholoop} into Eq.~\eqref{eveq d origin}, the evolution equations for the energy density and velocity of strings can be written as
\begin{align}
    \dot{\rho} &= -2H(1+v^2)\rho - P_{\rm loop}\tilde{c} v\rho\frac{\xi}{L^2},\\
     \dot{{v}} &= (1-{v}^2)\left(\frac{k(v)}{\xi}-2H{v}\right)\,.
\end{align}

It is convenient to express $L(t)$ in the form
\begin{equation}
 L(t)=\gamma(t)t\,,
 \label{eq:gamma}
\end{equation}
where $\gamma(t)$ becomes constant in the scaling regime.
The corresponding evolution equation for $\gamma$ is then obtained as
\begin{align}
    \frac{\dot{\gamma}}{\gamma}&=\frac{1}{2t}\Bigg(2Ht(1+v^2)-2+P_{\rm loop} \frac{c_{\xi}\tilde{c}v}{\gamma^2}\Bigg)\,,\label{eq:eveq of gamma with eff}
\end{align}
while the velocity evolution equation becomes
\begin{equation}
    \dot{v} =\frac{1-v^2}{t}\left(\frac{k(v)}{\xi}t-2Hvt\right)\,.\label{eq:eveq of v with eff}
\end{equation}
Here, we assume the following form for $\xi$:
\begin{align}
    \xi &= c_{{\xi}}t\,\label{eq:eveq of correlation length},
\end{align}
where $c_\xi$ is a dimensionless constant that characterizes the correlation length of string network.
In our numerical calculations, we set $c_\xi$ as follows so that the results for $P_{\rm loop}=1$ agree with those obtained using the standard VOS equations:
\begin{align}
    c_\xi  
= \begin{cases}
0.27 & \text{in RD}, \\
0.62 & \text{in MD}.
\end{cases}
\label{eq:cxi}
\end{align}

The equations presented above constitute the extended VOS model and are motivated by qualitative arguments and numerical results.
Alternatively, one can derive a different set of VOS equations by assuming $\xi=L$ and phenomenologically incorporating the reconnection probability to reproduce the results of numerical simulations.
This formulation is also commonly adopted in the literature.
Despite the differences in their formulations, both approaches provide consistent descriptions within the current level of accuracy.

\section*{Acknowledgements}
This work was supported by Graduate Program on Physics for the Universe (GP-PU), Tohoku University.


\bibliography{reference}

@article{NANOGrav:2023gor,
    author = "Agazie, Gabriella and others",
    collaboration = "NANOGrav",
    title = "{The NANOGrav 15 yr Data Set: Evidence for a Gravitational-wave Background}",
    eprint = "2306.16213",
    archivePrefix = "arXiv",
    primaryClass = "astro-ph.HE",
    doi = "10.3847/2041-8213/acdac6",
    journal = "Astrophys. J. Lett.",
    volume = "951",
    number = "1",
    pages = "L8",
    year = "2023"
}

@article{Vilenkin:1981bx,
    author = "Vilenkin, A.",
    title = "{Gravitational radiation from cosmic strings}",
    doi = "10.1016/0370-2693(81)91144-8",
    journal = "Phys. Lett. B",
    volume = "107",
    pages = "47--50",
    year = "1981"
}

@article{Vachaspati:1984gt,
    author = "Vachaspati, Tanmay and Vilenkin, Alexander",
    title = "{Gravitational Radiation from Cosmic Strings}",
    reportNumber = "HUTP-84/A065",
    doi = "10.1103/PhysRevD.31.3052",
    journal = "Phys. Rev. D",
    volume = "31",
    pages = "3052",
    year = "1985"
}

@book{Vilenkin:2000jqa,
    author = "Vilenkin, A. and Shellard, E. P. S.",
    title = "{Cosmic Strings and Other Topological Defects}",
    isbn = "978-0-521-65476-0",
    publisher = "Cambridge University Press",
    month = "7",
    year = "2000"
}

@article{Ananda:2006af,
    author = "Ananda, Kishore N. and Clarkson, Chris and Wands, David",
    title = "{The Cosmological gravitational wave background from primordial density perturbations}",
    eprint = "gr-qc/0612013",
    archivePrefix = "arXiv",
    doi = "10.1103/PhysRevD.75.123518",
    journal = "Phys. Rev. D",
    volume = "75",
    pages = "123518",
    year = "2007"
}

@article{Baumann:2007zm,
    author = "Baumann, Daniel and Steinhardt, Paul J. and Takahashi, Keitaro and Ichiki, Kiyotomo",
    title = "{Gravitational Wave Spectrum Induced by Primordial Scalar Perturbations}",
    eprint = "hep-th/0703290",
    archivePrefix = "arXiv",
    doi = "10.1103/PhysRevD.76.084019",
    journal = "Phys. Rev. D",
    volume = "76",
    pages = "084019",
    year = "2007"
}

@article{Kohri:2018awv,
    author = "Kohri, Kazunori and Terada, Takahiro",
    title = "{Semianalytic calculation of gravitational wave spectrum nonlinearly induced from primordial curvature perturbations}",
    eprint = "1804.08577",
    archivePrefix = "arXiv",
    primaryClass = "gr-qc",
    reportNumber = "KEK-TH-2046, KEK-COSMO-223",
    doi = "10.1103/PhysRevD.97.123532",
    journal = "Phys. Rev. D",
    volume = "97",
    number = "12",
    pages = "123532",
    year = "2018"
}

@article{Kosowsky:1992vn,
    author = "Kosowsky, Arthur and Turner, Michael S.",
    title = "{Gravitational radiation from colliding vacuum bubbles: envelope approximation to many bubble collisions}",
    eprint = "astro-ph/9211004",
    archivePrefix = "arXiv",
    reportNumber = "FERMILAB-PUB-92-295-A",
    doi = "10.1103/PhysRevD.47.4372",
    journal = "Phys. Rev. D",
    volume = "47",
    pages = "4372--4391",
    year = "1993"
}

@article{Huber:2008hg,
    author = "Huber, Stephan J. and Konstandin, Thomas",
    title = "{Gravitational Wave Production by Collisions: More Bubbles}",
    eprint = "0806.1828",
    archivePrefix = "arXiv",
    primaryClass = "hep-ph",
    doi = "10.1088/1475-7516/2008/09/022",
    journal = "JCAP",
    volume = "09",
    pages = "022",
    year = "2008"
}

@article{Caprini:2009fx,
    author = "Caprini, Chiara and Durrer, Ruth and Konstandin, Thomas and Servant, Geraldine",
    title = "{General Properties of the Gravitational Wave Spectrum from Phase Transitions}",
    eprint = "0901.1661",
    archivePrefix = "arXiv",
    primaryClass = "astro-ph.CO",
    doi = "10.1103/PhysRevD.79.083519",
    journal = "Phys. Rev. D",
    volume = "79",
    pages = "083519",
    year = "2009"
}

@article{Jinno:2016vai,
    author = "Jinno, Ryusuke and Takimoto, Masahiro",
    title = "{Gravitational waves from bubble collisions: An analytic derivation}",
    eprint = "1605.01403",
    archivePrefix = "arXiv",
    primaryClass = "astro-ph.CO",
    reportNumber = "KEK-TH-1900",
    doi = "10.1103/PhysRevD.95.024009",
    journal = "Phys. Rev. D",
    volume = "95",
    number = "2",
    pages = "024009",
    year = "2017"
}

@article{Kawasaki:2011vv,
    author = "Kawasaki, Masahiro and Saikawa, Ken'ichi",
    title = "{Study of gravitational radiation from cosmic domain walls}",
    eprint = "1102.5628",
    archivePrefix = "arXiv",
    primaryClass = "astro-ph.CO",
    reportNumber = "ICRR-REPORT-581-2010-14, IPMU11-0032",
    doi = "10.1088/1475-7516/2011/09/008",
    journal = "JCAP",
    volume = "09",
    pages = "008",
    year = "2011"
}

@article{Hiramatsu:2013qaa,
    author = "Hiramatsu, Takashi and Kawasaki, Masahiro and Saikawa, Ken'ichi",
    title = "{On the estimation of gravitational wave spectrum from cosmic domain walls}",
    eprint = "1309.5001",
    archivePrefix = "arXiv",
    primaryClass = "astro-ph.CO",
    reportNumber = "ICRR-REPORT-659-2013-8, IPMU13-0182, YITP-13-87",
    doi = "10.1088/1475-7516/2014/02/031",
    journal = "JCAP",
    volume = "02",
    pages = "031",
    year = "2014"
}

@article{Gruber:2024pqh,
    author = {Gr{\"u}ber, D. and Sousa, L. and Avelino, P. P.},
    title = "{Stochastic gravitational wave background generated by domain wall networks}",
    eprint = "2403.09816",
    archivePrefix = "arXiv",
    primaryClass = "gr-qc",
    doi = "10.1103/PhysRevD.110.023505",
    journal = "Phys. Rev. D",
    volume = "110",
    number = "2",
    pages = "023505",
    year = "2024"
}

@article{Nakamura:2025ptd,
    author = "Nakamura, Kazuto and Yamada, Masaki",
    title = "{Delayed scaling of multitype cosmic $F$- and $D$-strings in velocity-dependent one-scale models}",
    eprint = "2512.16821",
    archivePrefix = "arXiv",
    primaryClass = "hep-ph",
    reportNumber = "TU-1293",
    doi = "10.1103/4tkt-pfk2",
    journal = "Phys. Rev. D",
    volume = "113",
    number = "6",
    pages = "063537",
    year = "2026"
}

@article{Yamada:2022imq,
    author = "Yamada, Masaki and Yonekura, Kazuya",
    title = "{Cosmic strings from pure Yang{\textendash}Mills theory}",
    eprint = "2204.13123",
    archivePrefix = "arXiv",
    primaryClass = "hep-th",
    reportNumber = "TU-1152",
    doi = "10.1103/PhysRevD.106.123515",
    journal = "Phys. Rev. D",
    volume = "106",
    number = "12",
    pages = "123515",
    year = "2022"
}

@article{NANOGrav:2023hvm,
    author = "Afzal, Adeela and others",
    collaboration = "NANOGrav",
    title = "{The NANOGrav 15 yr Data Set: Search for Signals from New Physics}",
    eprint = "2306.16219",
    archivePrefix = "arXiv",
    primaryClass = "astro-ph.HE",
    reportNumber = "FERMILAB-PUB-23-589-T",
    doi = "10.3847/2041-8213/acdc91",
    journal = "Astrophys. J. Lett.",
    volume = "951",
    number = "1",
    pages = "L11",
    year = "2023",
    note = "[Erratum: Astrophys.J.Lett. 971, L27 (2024), Erratum: Astrophys.J. 971, L27 (2024)]"
}

@article{Weinberg:2003ur,
    author = "Weinberg, Steven",
    title = "{Damping of tensor modes in cosmology}",
    eprint = "astro-ph/0306304",
    archivePrefix = "arXiv",
    reportNumber = "UTTG-02-03",
    doi = "10.1103/PhysRevD.69.023503",
    journal = "Phys. Rev. D",
    volume = "69",
    pages = "023503",
    year = "2004"
}

@article{Hawking:1966qi,
    author = "Hawking, S. W.",
    title = "{Perturbations of an expanding universe}",
    doi = "10.1086/148793",
    journal = "Astrophys. J.",
    volume = "145",
    pages = "544--554",
    year = "1966"
}

@article{Goswami:2016tsu,
    author = "Goswami, Gaurav and Chakravarty, Girish Kumar and Mohanty, Subhendra and Prasanna, A. R.",
    title = "{Constraints on cosmological viscosity and self interacting dark matter from gravitational wave observations}",
    eprint = "1603.02635",
    archivePrefix = "arXiv",
    primaryClass = "hep-ph",
    doi = "10.1103/PhysRevD.95.103509",
    journal = "Phys. Rev. D",
    volume = "95",
    number = "10",
    pages = "103509",
    year = "2017"
}

@article{Baym:2017xvh,
    author = "Baym, Gordon and Patil, Subodh P. and Pethick, C. J.",
    title = "{Damping of gravitational waves by matter}",
    eprint = "1707.05192",
    archivePrefix = "arXiv",
    primaryClass = "gr-qc",
    reportNumber = "NORDITA-2017-069",
    doi = "10.1103/PhysRevD.96.084033",
    journal = "Phys. Rev. D",
    volume = "96",
    number = "8",
    pages = "084033",
    year = "2017"
}

@article{Chluba:2014qia,
    author = "Chluba, Jens and Dai, Liang and Grin, Daniel and Amin, Mustafa and Kamionkowski, Marc",
    title = "{Spectral distortions from the dissipation of tensor perturbations}",
    eprint = "1407.3653",
    archivePrefix = "arXiv",
    primaryClass = "astro-ph.CO",
    doi = "10.1093/mnras/stu2277",
    journal = "Mon. Not. Roy. Astron. Soc.",
    volume = "446",
    pages = "2871--2886",
    year = "2015"
}

@article{Fanizza:2025ykc,
    author = "Fanizza, Giuseppe and Pavone, Eliseo and Tedesco, Luigi",
    title = "{Freeze-out and spectral running of primordial gravitational waves in viscous cosmology}",
    eprint = "2512.04011",
    archivePrefix = "arXiv",
    primaryClass = "astro-ph.CO",
    doi = "10.1088/1475-7516/2026/04/016",
    journal = "JCAP",
    volume = "04",
    pages = "016",
    year = "2026"
}

@article{Mondal:2023xjx,
    author = "Mondal, Rajesh and Barkana, Rennan",
    title = "{Prospects for precision cosmology with the 21{\,}cm signal from the dark ages}",
    eprint = "2305.08593",
    archivePrefix = "arXiv",
    primaryClass = "astro-ph.CO",
    doi = "10.1038/s41550-023-02057-y",
    journal = "Nature Astron.",
    volume = "7",
    number = "9",
    pages = "1025--1030",
    year = "2023"
}

@article{Pritchard:2011xb,
    author = "Pritchard, Jonathan R. and Loeb, Abraham",
    title = "{21-cm cosmology}",
    eprint = "1109.6012",
    archivePrefix = "arXiv",
    primaryClass = "astro-ph.CO",
    doi = "10.1088/0034-4885/75/8/086901",
    journal = "Rept. Prog. Phys.",
    volume = "75",
    pages = "086901",
    year = "2012"
}

@article{Caldwell:1991jj,
    author = "Caldwell, R. R. and Allen, Bruce",
    title = "{Cosmological constraints on cosmic string gravitational radiation}",
    reportNumber = "WISC-MILW-91-TH-14",
    doi = "10.1103/PhysRevD.45.3447",
    journal = "Phys. Rev. D",
    volume = "45",
    pages = "3447--3468",
    year = "1992"
}

@article{DePies:2007bm,
    author = "DePies, Matthew R. and Hogan, Craig J.",
    title = "{Stochastic Gravitational Wave Background from Light Cosmic Strings}",
    eprint = "astro-ph/0702335",
    archivePrefix = "arXiv",
    doi = "10.1103/PhysRevD.75.125006",
    journal = "Phys. Rev. D",
    volume = "75",
    pages = "125006",
    year = "2007"
}

@article{Sanidas:2012ee,
    author = "Sanidas, S. A. and Battye, R. A. and Stappers, B. W.",
    title = "{Constraints on cosmic string tension imposed by the limit on the stochastic gravitational wave background from the European Pulsar Timing Array}",
    eprint = "1201.2419",
    archivePrefix = "arXiv",
    primaryClass = "astro-ph.CO",
    doi = "10.1103/PhysRevD.85.122003",
    journal = "Phys. Rev. D",
    volume = "85",
    pages = "122003",
    year = "2012"
}

@article{Sousa:2013aaa,
    author = "Sousa, L. and Avelino, P. P.",
    title = "{Stochastic Gravitational Wave Background generated by Cosmic String Networks: Velocity-Dependent One-Scale model versus Scale-Invariant Evolution}",
    eprint = "1304.2445",
    archivePrefix = "arXiv",
    primaryClass = "astro-ph.CO",
    doi = "10.1103/PhysRevD.88.023516",
    journal = "Phys. Rev. D",
    volume = "88",
    number = "2",
    pages = "023516",
    year = "2013"
}

@article{Sousa:2016ggw,
    author = "Sousa, L. and Avelino, P. P.",
    title = "{Probing Cosmic Superstrings with Gravitational Waves}",
    eprint = "1606.05585",
    archivePrefix = "arXiv",
    primaryClass = "astro-ph.CO",
    doi = "10.1103/PhysRevD.94.063529",
    journal = "Phys. Rev. D",
    volume = "94",
    number = "6",
    pages = "063529",
    year = "2016"
}

@article{Schmitz:2024gds,
    author = "Schmitz, Kai and Schroeder, Tobias",
    title = "{Gravitational waves from cosmic strings for pedestrians}",
    eprint = "2412.20907",
    archivePrefix = "arXiv",
    primaryClass = "astro-ph.CO",
    doi = "10.1088/1475-7516/2026/01/025",
    journal = "JCAP",
    volume = "01",
    pages = "025",
    year = "2026"
}

@article{Blanco-Pillado:2013qja,
    author = "Blanco-Pillado, Jose J. and Olum, Ken D. and Shlaer, Benjamin",
    title = "{The number of cosmic string loops}",
    eprint = "1309.6637",
    archivePrefix = "arXiv",
    primaryClass = "astro-ph.CO",
    doi = "10.1103/PhysRevD.89.023512",
    journal = "Phys. Rev. D",
    volume = "89",
    number = "2",
    pages = "023512",
    year = "2014"
}

@article{Auclair:2019wcv,
    author = "Auclair, Pierre and others",
    title = "{Probing the gravitational wave background from cosmic strings with LISA}",
    eprint = "1909.00819",
    archivePrefix = "arXiv",
    primaryClass = "astro-ph.CO",
    doi = "10.1088/1475-7516/2020/04/034",
    journal = "JCAP",
    volume = "04",
    pages = "034",
    year = "2020"
}

@article{Burden:1985md,
    author = "Burden, C. J.",
    title = "{Gravitational Radiation From a Particular Class of Cosmic Strings}",
    reportNumber = "Print-85-0745 (GLASGOW)",
    doi = "10.1016/0370-2693(85)90326-0",
    journal = "Phys. Lett. B",
    volume = "164",
    pages = "277--281",
    year = "1985"
}

@article{Garfinkle:1987yw,
    author = "Garfinkle, David and Vachaspati, Tanmay",
    title = "{Radiation From Kinky, Cuspless Cosmic Loops}",
    reportNumber = "Print-87-0513 (WASH.U.,ST.LOUIS)",
    doi = "10.1103/PhysRevD.36.2229",
    journal = "Phys. Rev. D",
    volume = "36",
    pages = "2229",
    year = "1987"
}

@article{Blanco-Pillado:2017oxo,
    author = "Blanco-Pillado, Jose J. and Olum, Ken D.",
    title = "{Stochastic gravitational wave background from smoothed cosmic string loops}",
    eprint = "1709.02693",
    archivePrefix = "arXiv",
    primaryClass = "astro-ph.CO",
    doi = "10.1103/PhysRevD.96.104046",
    journal = "Phys. Rev. D",
    volume = "96",
    number = "10",
    pages = "104046",
    year = "2017"
}

@article{Planck:2018vyg,
    author = "Aghanim, N. and others",
    collaboration = "Planck",
    title = "{Planck 2018 results. VI. Cosmological parameters}",
    eprint = "1807.06209",
    archivePrefix = "arXiv",
    primaryClass = "astro-ph.CO",
    doi = "10.1051/0004-6361/201833910",
    journal = "Astron. Astrophys.",
    volume = "641",
    pages = "A6",
    year = "2020",
    note = "[Erratum: Astron.Astrophys. 652, C4 (2021)]"
}

@article{ParticleDataGroup:2024cfk,
    author = "Navas, S. and others",
    collaboration = "Particle Data Group",
    title = "{Review of particle physics}",
    doi = "10.1103/PhysRevD.110.030001",
    journal = "Phys. Rev. D",
    volume = "110",
    number = "3",
    pages = "030001",
    year = "2024"
}

@article{Avgoustidis:2007aa,
    author = "Avgoustidis, A. and Shellard, E. P. S.",
    title = "{Velocity-Dependent Models for Non-Abelian/Entangled String Networks}",
    eprint = "0705.3395",
    archivePrefix = "arXiv",
    primaryClass = "astro-ph",
    reportNumber = "UB-ECM-PF-07-11, DAMTP-2007-46",
    doi = "10.1103/PhysRevD.78.103510",
    journal = "Phys. Rev. D",
    volume = "78",
    pages = "103510",
    year = "2008",
    note = "[Erratum: Phys.Rev.D 80, 129907 (2009)]"
}

@article{Avgoustidis:2009ke,
    author = "Avgoustidis, Anastasios and Copeland, Edmund J.",
    title = "{The effect of kinematic constraints on multi-tension string network evolution}",
    eprint = "0912.4004",
    archivePrefix = "arXiv",
    primaryClass = "hep-ph",
    doi = "10.1103/PhysRevD.81.063517",
    journal = "Phys. Rev. D",
    volume = "81",
    pages = "063517",
    year = "2010"
}

@article{Pourtsidou:2010gu,
    author = "Pourtsidou, A. and Avgoustidis, A. and Copeland, E. J. and Pogosian, L. and Steer, D. A.",
    title = "{Scaling configurations of cosmic superstring networks and their cosmological implications}",
    eprint = "1012.5014",
    archivePrefix = "arXiv",
    primaryClass = "astro-ph.CO",
    doi = "10.1103/PhysRevD.83.063525",
    journal = "Phys. Rev. D",
    volume = "83",
    pages = "063525",
    year = "2011"
}

@article{Martins:2000cs,
    author = "Martins, C. J. A. P. and Shellard, E. P. S.",
    title = "{Extending the velocity dependent one scale string evolution model}",
    eprint = "hep-ph/0003298",
    archivePrefix = "arXiv",
    doi = "10.1103/PhysRevD.65.043514",
    journal = "Phys. Rev. D",
    volume = "65",
    pages = "043514",
    year = "2002"
}

@article{Martins:2005es,
    author = "Martins, C. J. A. P. and Shellard, E. P. S.",
    title = "{Fractal properties and small-scale structure of cosmic string networks}",
    eprint = "astro-ph/0511792",
    archivePrefix = "arXiv",
    doi = "10.1103/PhysRevD.73.043515",
    journal = "Phys. Rev. D",
    volume = "73",
    pages = "043515",
    year = "2006"
}

@article{Avgoustidis:2005nv,
    author = "Avgoustidis, Anastasios and Shellard, E. P. S.",
    title = "{Effect of reconnection probability on cosmic (super)string network density}",
    eprint = "astro-ph/0512582",
    archivePrefix = "arXiv",
    reportNumber = "DAMTP-2005-133",
    doi = "10.1103/PhysRevD.73.041301",
    journal = "Phys. Rev. D",
    volume = "73",
    pages = "041301",
    year = "2006"
}

@article{1990ApJ...361..300F,
    author  = {Foster, R. S. and Backer, D. C.},
    title   = {Constructing a Pulsar Timing Array},
    journal = {Astrophys. J.},
    volume  = {361},
    pages   = {300--308},
    year    = {1990},
    doi     = {10.1086/169195}
}

@article{Saikawa:2018rcs,
    author = "Saikawa, Ken'ichi and Shirai, Satoshi",
    title = "{Primordial gravitational waves, precisely: The role of thermodynamics in the Standard Model}",
    eprint = "1803.01038",
    archivePrefix = "arXiv",
    primaryClass = "hep-ph",
    reportNumber = "IPMU18-0037, MPP-2018-19",
    doi = "10.1088/1475-7516/2018/05/035",
    journal = "JCAP",
    volume = "05",
    pages = "035",
    year = "2018"
}

@article{Ellis:2023tsl,
    author = "Ellis, John and Lewicki, Marek and Lin, Chunshan and Vaskonen, Ville",
    title = "{Cosmic superstrings revisited in light of NANOGrav 15-year data}",
    eprint = "2306.17147",
    archivePrefix = "arXiv",
    primaryClass = "astro-ph.CO",
    reportNumber = "KCL-PH-TH/2023-38, CERN-TH-2023-126, AION-REPORT/2023-07",
    doi = "10.1103/PhysRevD.108.103511",
    journal = "Phys. Rev. D",
    volume = "108",
    number = "10",
    pages = "103511",
    year = "2023"
}

@article{Buchmuller:2020lbh,
    author = "Buchmuller, Wilfried and Domcke, Valerie and Schmitz, Kai",
    title = "{From NANOGrav to LIGO with metastable cosmic strings}",
    eprint = "2009.10649",
    archivePrefix = "arXiv",
    primaryClass = "astro-ph.CO",
    reportNumber = "CERN-TH-2020-157, DESY 20-154, DESY-20-154",
    doi = "10.1016/j.physletb.2020.135914",
    journal = "Phys. Lett. B",
    volume = "811",
    pages = "135914",
    year = "2020"
}

\end{document}